\documentclass[11pt]{article}
\usepackage[utf8]{inputenc}
\usepackage{color}
\usepackage{float}
\usepackage{amsmath}
\usepackage{amsthm}
\usepackage{amssymb}
\usepackage[bookmarks=false,
 breaklinks=false,pdfborder={0 0 1},backref=false,colorlinks=true]
 {hyperref}
\hypersetup{
 allcolors=blue}

\makeatletter

\floatstyle{ruled}
\newfloat{algorithm}{tbp}{loa}
\providecommand{\algorithmname}{Algorithm}
\floatname{algorithm}{\protect\algorithmname}

\@ifundefined{date}{}{\date{}}

\newcommand{\R}{\mathbb R}
\newcommand{\eps}{\varepsilon}
\newcommand{\tr}{\operatorname{tr}}
\newcommand{\E}{\mathbb E}
\newcommand{\Span}{\operatorname{span}}
\newcommand{\im}{\operatorname{im}}

\usepackage{fullpage}
\usepackage{algpseudocodex}
\algrenewcommand\algorithmicrequire{\textbf{Input:}}
\algrenewcommand\algorithmicensure{\textbf{Output:}}

\makeatother

\theoremstyle{plain}
\newtheorem{thm}{\protect\theoremname}
\newtheorem{cor}{\protect\corollaryname}
\newtheorem{lem}{\protect\lemmaname}
\theoremstyle{remark}
\newtheorem{claim}{\protect\claimname}
\providecommand{\claimname}{Claim}
\providecommand{\corollaryname}{Corollary}
\providecommand{\lemmaname}{Lemma}
\providecommand{\theoremname}{Theorem}

\begin{document}
\global\long\def\R{\mathbb{R}}%
\global\long\def\eps{\epsilon}%
\global\long\def\operatorname#1{\mathrm{#1}}%
\global\long\def\Span{\mathrm{Span}}%
\global\long\def\im{\mathrm{im}}%
\global\long\def\E{\mathbb{E}}%
\global\long\def\tr{\mathrm{Tr}}%
\global\long\def\supp{\mathrm{supp}}%

\allowdisplaybreaks
\title{An Improved Rescaled Perceptron Algorithm for Differentially Private Linear Programming}
\author{
  Alina Ene\thanks{Department of Computer Science, Boston University, \texttt{aene@bu.edu}. This work was supported in part by a grant of access to OpenAI models through the ChatGPT for Academic Researchers program.} \and
  Huy L. Nguyen\thanks{Khoury College of Computer Sciences, Northeastern University, \texttt{hu.nguyen@northeastern.edu}. This work was supported in part by NSF CCF 2311649 and a gift from Apple Inc.} \and
 Ta Duy Nguyen\thanks{\texttt{taduy@bu.edu}.} \and
 Adrian Vladu\thanks{Department of Computer Science, Georgetown University, \texttt{adrian.vladu@georgetown.edu}.}
}
\date{}
\maketitle
\begin{abstract}
We consider the problem of finding a solution to a general linear
program in the setting where the main constraints are the private
data of individuals, and the goal is to design an $(\epsilon,\delta)$-differentially
private algorithm that satisfies as many of the constraints as possible.
We give a polynomial-time private rescaled Perceptron algorithm for
general linear programs in $d$ dimensions that constructs a solution
violating at most $\widetilde{O}\left(d^{2}/\epsilon\right)$ constraints,
which improves upon the previous algorithm of Ene-Nguyen-Nguyen-Vladu
(RANDOM 2025) that violates $\widetilde{O}(d^{4}/\eps)$ constraints.

\end{abstract}

\section{Introduction }\label{sec:problem}

We consider the problem of finding a feasible solution to a general
linear program in the setting where each main constraint is the private
data of an individual. More precisely, we are given a linear program
$Ax\leq b,x\geq0$ with bounded integer coefficients, where each of
the constraints $Ax\leq b$ is the private data of an individual and
the non-negativity constraints $x\geq0$ are public. In order to ensure
privacy, it is necessary to violate some of the constraints, and the
goal is to design an $(\epsilon,\delta)$-differentially private algorithm
that returns a solution satisfying as many constraints as possible.
We consider add/remove adjacency where two LPs are neighboring if
one LP can be obtained from the other by adding or removing a constraint. 

Constraint-private linear programs arise in many settings. For example,
in linear classification, each labeled example is the private data
of an individual and there is a constraint that the example is correctly
classified \cite{DBLP:conf/alt/NguyenUZ20,DBLP:conf/colt/BunCS20,DBLP:conf/icml/WangZW25}.
The objective of satisfying as many constraints as possible corresponds
to minimizing the number of misclassified points, which is meaningful
and well studied even without privacy. Other examples include resource
allocation where each constraint captures each user's private demand
\cite{hsu,DBLP:journals/tac/HanTP17,DvorkinFVPK21} and combinatorial
optimization problems such as vertex and set cover where each constraint
correspond to private elements that need to be covered \cite{hsu}.

Existing hardness results for privately learning subspaces imply that
any $(\epsilon,\delta)$-differentially private algorithm needs to
violate $\Omega(d)$ constraints where $d$ is the dimension \cite{span}.
On the positive side, Kaplan et al. \cite{span} give a polynomial
time algorithm that violates $\widetilde{O}(d^{9}/\epsilon)$ constraints.
Building on this work, Ene et al. \cite{privateLP} obtained an improved
guarantee of $\widetilde{O}(d^{4}/\epsilon)$ violated constraints.
Both of these works follow a common template that reduces a general
LP to solving a sequence of LPs with positive margin, where the margin
captures the minimum distance from a feasible solution to the hyperplanes
defined by the main constraints. Finding a feasible solution to a
positive margin LP is closely related to finding a linear classifier
for linearly separable examples, and thus we can build on algorithms
for the latter such as the classical Perceptron algorithm and its
variants with improved dependency on the margin \cite{dv,DBLP:journals/siamjo/SoheiliP12,psdet,hr}.
Kaplan et al. and Ene et al. design private variants of the algorithms
of the rescaled Perceptron algorithms of Dunagan and Vempala \cite{dv}
and Hoberg and Rothvoss \cite{hr} respectively. The former algorithm
violates $\widetilde{O}\left(d^{5}\log^{3/2}\left(1/\rho\right)/\epsilon\right)$
constraints and the latter violates $\widetilde{O}\left(d^{2}\sqrt{\log\left(1/\rho\right)}/\epsilon\right)$
constraints, where $\rho$ is the margin. 

In this work, we make further progress towards bridging the remaining
gap between the lower and upper bounds, and we obtain an algorithm
for general LPs with $\widetilde{O}(d^{2}/\epsilon)$ violated constraints.
To this end, we depart from the template used in these prior works
and design a rescaled Perceptron algorithm that solves the (possibly
zero margin) LP directly. Instead of using a reduction to positive
margin LPs, our algorithm uses the maximum-support framework developed
by the work of Dadush et al. \cite{dvz} for non-private LPs. Our
private maximum-support algorithm violates $\widetilde{O}\left(d^{3/2}\sqrt{\log\left(1/\omega\right)}/\epsilon+d^{2}/\epsilon\right)$
constraints, where $\omega$ is at least the margin of all the constraints
that are made slack by some feasible solution. For a general LP with
bounded integer coefficients, we have $\log\left(1/\omega\right)\leq\widetilde{O}(d)$,
and thus the number of violated constraints is $\widetilde{O}\left(d^{2}/\epsilon\right)$. 

Our algorithm instantiates the maximum-support framework with an improved
rescaled Perceptron algorithm. Our rescaled Perceptron algorithm builds
on the prior work of Hoberg and Rothvoss \cite{hr} and its extension
to the private setting due to Ene et al. \cite{privateLP}, but it
departs from them in the rescaling approach, leading to an improved
number of iterations and violated constraints.

\subsection{Our contributions}

We now state our main contributions. We note at the outset that a
(constraint private) LP in general form $A'x\leq b,x\geq0$ can be
reduced to a (constraint private) homogeneous LP of the form $Ax\geq0,x\neq0$
of comparable size \cite{dv}. In the following, we consider the problem
of finding a feasible solution to a homogeneous LP, i.e., find a non-zero
vector $x$ satisfying $Ax\geq0$. In the private setting, each row
$a_{i}$ of the constraint matrix $A$ is the private data of user
$i$ and two constraint matrices are neighbors if one can be obtained
from the other by adding or removing a single row.

Our first contribution is a non-private algorithm (Algorithm \ref{alg:exact})
for solving a general homogeneous LP $Ax\geq0,x\neq0$. The algorithm
is based on the maximum-support framework of Dadush et al. \cite{dvz}
and it constructs a unit-length vector $x$ satisfying $Ax\geq0$.
The returned vector $x$ is a maximum-support solution, meaning that
the support of $Ax$ is maximized (equivalently, the number of constraints
that are slack is maximized). Our algorithm combines the maximum-support
approach with an iterative approach that builds on the rescaled Perceptron
algorithm of Hoberg and Rothvoss \cite{hr}. Compared to their algorithm
with ordinary Perceptron updates, our algorithm uses a different rescaling
approach and it achieves an $O(d)$ factor improvement in the number
of iterations.
\begin{thm}
\label{thm:exact} Consider a homogeneous LP $Ax\geq0,x\neq0$ where
$x\in\R^{d}$. Let $\omega$ be the width of the LP (eqn. \eqref{eq:width}).
Let $\beta\in(0,1/2)$. Given a value $\omega_{0}\leq\omega$ as input,
with probability $1-\beta$, Algorithm \ref{alg:exact} returns a
maximum-support solution to the LP if the LP is feasible and it returns
the zero vector otherwise. The algorithm uses $O\left(d^{2}\log(2d/\omega_{0})+d\log(1/\beta)\right)$
Perceptron updates, at most $d$ compressions, and $O\left((nd^{2}+d^{3})\bigl(d\log(2d/\omega_{0})+\log(1/\beta)\bigr)\right)$
arithmetic operations. 
\end{thm}
Our next contribution is a private variant of the above algorithm,
shown in Algorithm \ref{alg:private}. The algorithm builds on the
approach of Ene et al. \cite{privateLP} to privatize the updates,
and the private span subroutine of Kaplan et al. \cite{span} to privately
release the subspace defined by tight constraints identified by the
algorithm. We also build on the binary tree mechanism \cite{dworktree,chantree}
in order to reduce the number of violated constraints due to the private
span releases.

\begin{thm}
\label{thm:main} Consider a homogeneous LP $Ax\geq0,x\neq0$ where
$x\in\R^{d}$. Let $\omega$ be the width of the LP (eqn. \eqref{eq:width})
and $T^{*}$ be the maximum-support set (eqn. \eqref{eq:maximum-support-set}).
Let $\omega_{0}$ be a public value, $\epsilon\in(0,1]$ and $\delta\in(0,1/2)$
be the privacy parameters, and $\beta\in(0,1/2)$ be the failure probability.
Let $C$ be an absolute constant and
\begin{align*}
E_{{\rm a}} & =1+\frac{d}{\eps}\sqrt{\left(d\log\left(\frac{2d}{\omega_{0}}\right)+\log\frac{1}{\beta}\right)\log\left(\frac{Cd}{\beta\delta}\log\left(\frac{2d}{\omega_{0}}\right)\right)\log\frac{4}{\delta}}=\widetilde{O}\left(\frac{d^{3/2}}{\epsilon}\sqrt{\log\left(\frac{2}{\omega_{0}}\right)}\right).
\end{align*}
Algorithm \ref{alg:private} is $(\epsilon,\delta)$-differentially
private. Given a value $\omega_{0}\leq\omega$ as input, with probability
$1-\beta$, the algorithm returns a unit-length vector $x$ satisfying
\begin{align*}
\#\{i\in T^{*}:a^{\top}_{i}x\le0\} & \le O(E_{{\rm a}}),\\
\#\{i:a^{\top}_{i}x<0\} & \le O\left(E_{{\rm a}}+\frac{d^{2}\log^{2}(2d)}{\eps}\log\frac{2d}{\beta\delta}\right)
\end{align*}
if the LP has at least one feasible solution, and it returns a unit-length
vector or the zero vector otherwise. The algorithm uses $O\left(d^{2}\log\frac{d}{\omega_{0}}+d\log\frac{1}{\beta}\right)$
noisy Perceptron updates and a number of arithmetic and sampling operations
that is polynomial in \textup{$n$, $d$, $\log(1/\omega_{0})$, $1/\eps$,
$\log(1/\delta)$, }$\log(1/\beta)$.

\end{thm}
Finally, we consider non-homogeneous LPs with private inequalities
$Ax\le b$ and public constraints $x\ge0$. As in prior works \cite{span,privateLP},
we assume that the LP has integer coefficients and we let $H$ be
an upper bound on the absolute values of the coefficients. Building
on a reduction from a general in $d$ dimensions to a homogeneous
LPs in $d+1$ dimensions \cite{dv}, we give a differentially private
algorithm that solves a single homogeneous LP using Algorithm \ref{alg:private}.

\begin{cor}
\label{cor:lp-guarantee} Consider a general LP $Ax\leq b,x\geq0$
where the constraints $Ax\leq b$ are private and the constraints
$x\geq0$ are public. Suppose that $x\in\R^{d}$, the entries in $A$
and $b$ are integers with absolute value at most a given public integer
$H\geq1$, and the LP is feasible. Let $\epsilon\in(0,1]$ and $\delta\in(0,1/2)$
be the privacy parameters, and $\beta\in(0,1/2)$ be the failure probability.
There is an $(\epsilon,\delta)$-differentially private algorithm
that, with probability $1-\beta$, it returns a vector $x\geq0$ satisfying
\begin{align*}
\#\{i:a^{\top}_{i}x>b_{i}\} & \le O\left(\frac{d}{\eps}\sqrt{\left(d^{2}\log\left(2dH\right)+\log\frac{1}{\beta}\right)\log\frac{d^{2}\log\left(2dH\right)}{\beta\delta}\log\frac{1}{\delta}}+\frac{d^{2}\log^{2}(2d)}{\eps}\log\frac{2d}{\beta\delta}\right)\\
 & =\widetilde{O}\left(d^{2}/\eps\right).
\end{align*}

The algorithm uses $O(d^{3}\log\left(2dH\right)+d\log(1/\beta))$
noisy Perceptron updates and a number of arithmetic and sampling operations
that is polynomial in \textup{$n$, $d$, $\log H$, $1/\eps$, $\log(1/\delta)$,}
$\log(1/\beta)$.
\end{cor}

\subsection{Related work}

\textbf{Non-private LPs.} The classical Perceptron algorithm for homogeneous
LPs with positive margin $\rho$ uses $O(1/\rho^{2})$ updates. Dunagan
and Vempala \cite{dv} obtained a polynomial-time algorithm by periodically
rescaling the cone of feasible solutions. Belloni, Freund, and Vempala
\cite{bfv} extended this approach to conic systems. Peña and Soheili
\cite{psdet,psconic} developed deterministic rescaling and projection-and-rescaling
methods. Hoberg and Rothvoss \cite{hr} improved the cost of finding
a rescaling direction.

Identifying always-tight constraints can be done by a single LP \cite{frt}.
Chubanov \cite{chubanov} developed a polynomial projection algorithm
for linear feasibility. Dadush, Végh, and Zambelli \cite{dvz} address
zero-margin systems by finding nonnegative vectors of maximum support
in the kernel or the image of a matrix. Their image problem is directly
related to ours: if the rows of $A$ are $a^{\top}_{i}$, a maximum-support
point in $\im A\cap\R^{n}_{\ge0}$ is precisely the slack vector $Ax$
of a maximum-support feasible solution $x$. Their algorithm detects
always-tight constraints using the norms of transformed columns and
restricts the search to the corresponding orthogonal complement. Peña
and Soheili \cite{psmax} also obtain maximum-support solutions by
projection and rescaling, with a condition measure for the subspace
and its orthogonal complement. Our approach is closest to the image
algorithm of \cite{dvz}. We use fixed-length Perceptron blocks and
a rank-two rescaling update, and analyze the lengths of at most $d$
feasible points. This is useful when the rescalings and the identification
of tight constraints must be private.

\textbf{Private LPs.} Hsu, Roth, Roughgarden, and Ullman \cite{hsu}
initiated the study of differentially private LPs and distinguished
several privacy models. In the constraint-private model considered
here, a single record specifies an entire inequality. Kaplan et al.
\cite{span} developed private algorithms for linear equations and
LP feasibility. For general integer-coefficient LPs, their solver
gives a violation bound of $\widetilde{O}(d^{9}/\eps)$. Ene et al.
\cite{privateLP} improved this to $\widetilde{O}(d^{4}/\eps)$ by
using a private rescaled Perceptron algorithm and a refined reduction
that repeatedly solves a perturbed LP and identifies equality constraints.
For homogeneous LPs with positive margin $\rho>0$ they obtain $\widetilde{O}((d^{2}/\eps)\sqrt{\log(1/\rho)})$
violated constraints. 

For the more specialized class of positive LPs, Ene et al. \cite{positivelp}
use multiplicative weights to obtain dimension-dependent bounds for
packing and covering problems.

Our buffer tree adapts the binary-tree mechanism for continual release
\cite{dworktree,chantree}. Instead of releasing sums of records,
we release private spans of groups of tight constraints using the
algorithm of Kaplan et al. \cite{span}.

\textbf{Independent work. }In independent work, Chu and Zhang \cite{cz}
give a rescaled Perceptron algorithm for solving constraint-private
symmetric cone programs with positive margin. Their work considers
a more general problem but requires a positive margin, whereas our
work considers the special case of linear programs but we consider
general LPs with possibly zero margin. In the common setting of an
LP with a positive margin $\rho,$both algorithms achieve a guarantee
of $\widetilde{O}(d^{3/2}\sqrt{\log(1/\rho)}/\epsilon)$ violated
constraints via related rescaled Perceptron updates that build on
the prior works \cite{hr,privateLP}.

\paragraph{Acknowledgments.}

We used GPT models, starting with GPT 5.6 and most recently GPT 6.2
Astra, to develop the ideas, write the initial proofs, and check correctness.
The authors rewrote and verified all of the proofs.

\section{Preliminaries}\label{sec:prelim}

\textbf{Problem definition and notation.} We consider the problem
of finding a feasible solution to a homogeneous linear program of
the form $Ax\geq0,x\neq0$. We let $n$ be the number of constraints
and we let $d$ be the dimension (i.e., we have $A\in\R^{n\times d}$).
We let $a_{1},a_{2},\dots,a_{n}$ be the rows of $A$ and we assume
without loss of generality that the rows are non-zero vectors. The
rows are not necessarily distinct.

For an integer $n$ let $[n]=\{1,\ldots,n\}$. We write $\|\cdot\|$
for the Euclidean norm.

We let
\begin{equation}
K=\left\{ x\in\R^{d}:a^{\top}_{i}x\ge0\text{ for all }i\in[n]\right\} .\label{eq:cone}
\end{equation}
The set $K$ is a cone and $K\setminus\left\{ 0\right\} $ is the
set of all feasible solutions to the homogeneous LP.

We let
\begin{equation}
T^{*}=\{i\in[n]:a^{\top}_{i}x>0\text{ for some }x\in K\}.\label{eq:maximum-support-set}
\end{equation}
The support $\supp(z)$ of a vector $z$ is the set of indices $\left\{ i\colon z_{i}\neq0\right\} $
of the non-zero entries of $z$. We refer to a feasible LP solution
$x\in K\setminus\left\{ 0\right\} $ a maximum-support solution if
the support of $Ax$ has the largest size among all feasible solutions,
i.e., $x\in\arg\max_{y\in K\setminus\left\{ 0\right\} }\left|\supp(Ay)\right|$.
For every maximum-support solution $x$, we have $\supp(Ax)=T^{*}$.
We refer to $T^{*}$ as the maximum-support set.

We let
\begin{equation}
\omega=\min_{i\in T^{*}}\max_{x\in K,\left\Vert x\right\Vert \leq1}\frac{a^{\top}_{i}x}{\left\Vert a_{i}\right\Vert }>0.\label{eq:width}
\end{equation}
If $T^{*}=\emptyset,$we let $\omega=1$. We refer to $\omega$ as
the width of the LP. As shown in \cite{dvz}, the width is at least
the margin of the LP, where the margin is $\max_{x\in K,\left\Vert x\right\Vert \leq1}\min_{i\in[n]}\frac{a^{\top}_{i}x}{\left\Vert a_{i}\right\Vert }$.

We assume access to a public value $\omega_{0}\in(0,1]$ satisfying
\begin{equation}
\omega_{0}\le\omega.\label{eq:margin-lower-bound}
\end{equation}

For non-private LPs, we design an algorithm that returns a unit-length
maximum-support solution if $K\neq\left\{ 0\right\} $, and it returns
$0$ otherwise.

For constraint-private LPs where each constraint $a^{\top}_{i}x\geq0$
is the private data of user $i$, we design an $(\epsilon,\delta)$-differentially
private algorithm that returns a unit-length vector $x$ satisfying
a subset of the constraints if $K\neq\left\{ 0\right\} $. If $K=\left\{ 0\right\} $,
the algorithm returns either $0$ or a unit-length vector.

\textbf{Differential privacy.} Two constraint matrices $A,A'$ are
neighboring if one is obtained from the other by inserting or removing
a single row. An algorithm $\mathcal{M}$ is $(\eps,\delta)$-differentially
private if, for every ordered pair of neighboring inputs and every
measurable output event $\mathcal{E}$, 
\[
\Pr[\mathcal{M}(A)\in\mathcal{E}]\le e^{\eps}\Pr[\mathcal{M}(A')\in\mathcal{E}]+\delta.
\]
Here $\eps,\delta$ are the privacy parameters, and $\beta$ denotes
the failure probability in our utility guarantees. Any function of
the private output and public information satisfies the same privacy
guarantee (post-processing).

\textbf{Gaussian mechanism.} For a vector-valued function $\phi(A)\in\R^{k}$,
its $\ell_{2}$ sensitivity is 
\[
\Delta_{2}(\phi)=\sup_{A,A'\text{ neighboring}}\|\phi(A)-\phi(A')\|.
\]
The Gaussian mechanism releases $\phi(A)+\eta$, where $\eta\sim N(0,\sigma^{2}_{G}I_{k})$
for an appropriately chosen $\sigma_{G}$. In the privacy analysis,
we use the following equivalent privacy-loss moment bound. Let $f_{A},f_{A'}$
be the output densities of the Gaussian mechanism on neighboring inputs
and let $X\sim f_{A}$. Define $L_{X}=\log(f_{A}(X)/f_{A'}(X))$ and
$\rho=\Delta_{2}(\phi)^{2}/(2\sigma^{2}_{G})$. For every $\lambda>0$,
\begin{equation}
\E_{A}[\exp(\lambda L_{X})]\le\exp\big(\lambda(\lambda+1)\rho\big).\label{eq:gaussian-moment}
\end{equation}

To simplify certain bounds, we use the $\widetilde{O}/\widetilde{\Omega}$
notation to suppress poly-logarithmic terms in the dimension $d$,
$1/\delta$ where $\delta$ is the privacy parameter, and $1/\beta$
where $\beta$ is the failure probability. For non-homogeneous LPs
with integer coefficients at most $H$, the notation also suppresses
$\mathrm{poly}\log(H)$ terms.

\section{Algorithm for non-private homogeneous LPs}

In this section, we describe our algorithm for finding a maximum-support
solution to a homogeneous LP $Ax\geq0,x\neq0$, and prove Theorem
\ref{thm:exact}. The algorithm is shown in Algorithm \ref{alg:exact}.
The algorithm applies to a general homogeneous LP with possibly zero
margin, and it returns a maximum-support solution if the LP is feasible
and the zero vector otherwise. The algorithm identifies constraints
$i\notin T^{*}$ that are always tight and restricts the problem to
finding a solution in the orthogonal complement of the tight constraints
(note that this subspace contains every feasible solution). Between
these subspace restrictions, the algorithm runs blocks of $O(d)$
Perceptron updates that selects a subset of the rows, and uses them
to rescale the problem.

\subsection{Working coordinates and updates}\label{sec:coords-overview}

To describe our algorithms, we first introduce the working coordinates
and coordinate changes used in the algorithm. The algorithm maintains
a matrix $U\in\R^{d\times r}$ with $U^{\top}U=I_{r}$, whose column
span specifies the search subspace for the solution---that is, a
solution to the algorithm has the form $p=Uz$. The coordinates in
this subspace is $z=U^{\top}p$. The algorithm also maintains an invertible
map $F\in\R^{r\times r}$ to convert the coordinates to $y=Fz$, which
we refer to as the working coordinates. Given $y$ in the new subspace,
the original coordinates is $z=F^{-1}y$ and the solution is $p=UF^{-1}y$. 

Initially $U=F=I_{d}$, both $U$ and $F$ are updated with $r$ decreasing
during the algorithm. Let $R=F^{\top}F$. We refer to $R$ as the
metric, as it induces the norm $\left\Vert z\right\Vert _{R}:=\sqrt{z^{\top}Rz}=\left\Vert Fz\right\Vert $
which measures the Euclidean length of $z$ in the working coordinates.
There are two types of updates:

\textbf{Compression.} Compression identifies and filters tight rows
(i.e., rows $a_{i}$ for which $a^{\top}_{i}p=0$ for all $p\in K$)
to shrink the search subspace. To do the compression, let $S$ be
the span of tight rows at the current iteration, take a matrix $P$
with orthonormal columns spanning $(U^{\top}S)^{\perp}$ in $\mathbb{R}^{r}$.
Set the new $r$ to the number of columns of $P$ and update
\begin{align}
U^{+} & =UP, & (F^{+})^{\top}F^{+} & =P^{\top}RP.\label{eq:compress}
\end{align}
Compute the square map $F^{+}$ by a thin QR factorization $FP=Q_{0}F^{+}$
with orthonormal columns in $Q_{0}$. If the new dimension is zero,
use the empty maps. For $p\in\im U\cap S^{\perp}$, write $z=U^{\top}p$.
Because $z\perp U^{\top}S$, we have $PP^{\top}z=z$. Thus
\begin{align}
U^{+}P^{\top}z & =p,\nonumber \\
\|F^{+}P^{\top}z\|^{2} & =(P^{\top}z)^{\top}P^{\top}RP(P^{\top}z)=\|Fz\|^{2}.\label{eq:compression-preserves}
\end{align}
Also, $(U^{+})^{\top}a=P^{\top}U^{\top}a=0$ for every $a\in S$.
All later search subspaces are contained in the new search subspace,
so these rows continue to have zero slack.

\textbf{Rescaling.} Rescaling changes the working coordinates to shrink
the search ellipsoid's volume, thereby making progress when a Perceptron
block does not find a solution. To rescale, the algorithm uses two
vectors $W,V$ and tests
\begin{equation}
\|W\|^{2}\le16t,\text{ and }\|V\|^{2}\ge256t,\label{eq:accept}
\end{equation}
where $t$ be the block length specified in \eqref{eq:caps}. When
this condition passes, compute
\begin{align}
Q & =\frac{I+\alpha VV^{\top}-2\alpha WW^{\top}}{1+2\alpha t/d},\label{eq:rescale}
\end{align}
where $\alpha=1/(64t)$. Take $G$ as the upper Cholesky factor of
$Q$, i.e. $Q=G^{\top}G$ and let 
\begin{align}
F^{+} & =GF.
\end{align}
During rescaling, the original search space $U$ and dimension $r$
stay unchanged.

Let $F^{-\top}:=\left(F^{-1}\right)^{\top}=\left(F^{\top}\right)^{-1}$.
For each row $a_{i}$, define 
\begin{align}
c_{i} & =U^{\top}a_{i}: & \text{coordinates in the original subspace}\label{eq:coords}\\
q_{i} & =\frac{\left\Vert F^{-\top}c_{i}\right\Vert }{\left\Vert c_{i}\right\Vert }: & \text{ ratio of lengths between the original and working coordinates}\\
\widetilde{a}_{i} & =\frac{F^{-\top}c_{i}}{\left\Vert F^{-\top}c_{i}\right\Vert }: & \text{ normalized vector in the working coordinates}.
\end{align}
Above, $q_{i}$ and $\widetilde{a}_{i}$ are defined only for rows
with $c_{i}\neq0$.

\subsection{The algorithm}

\begin{algorithm}[H]
\caption{Non-private maximum-support Perceptron algorithm}\label{alg:exact}

\begin{algorithmic}[1]
\Require Rows $a_i\in\mathbb R^d$, width bound $\omega_0$, failure probability $\beta$.
\State Set $\theta,t,N,h$ as in \eqref{eq:caps}.
\State Initialize $r=d$, $U=F=I_d$, and  $\mathcal A=[n]$ the set of active rows.
\For{at most $N$ block attempts}
\Loop
\State Compute $c_i$ \eqref{eq:coords} for active rows $\mathcal A$.
\State Remove $\{i\in\mathcal A:c_i=0\}$ from $\mathcal A$; compute $q_i,\widetilde a_i$ for the remaining rows.
\State Set $B=\{i\in\mathcal A:q_i<\theta\}$.
\State If $B=\varnothing$,  \textbf{break}.
\State \textbf{Compress} by \eqref{eq:compress} with $S=\Span\{a_i:i\in B\}$ 
\State\textbf{Filtering}: remove $B$ from $\mathcal A$.
\State If {$r=0$}, return $0$.
\EndLoop
\State Run Algorithm~\ref{alg:exact-block}. If it finds a solution, \Return this solution.
\State If the output is the $h$th acceptance, \Return failure.
\EndFor\State \Return failure.\end{algorithmic}
\end{algorithm}

\begin{algorithm}[H]
\caption{One non-private fixed block}\label{alg:exact-block}

\begin{algorithmic}[1]
\Require Active normalized working rows $\widetilde a_i\in\mathbb R^r$ ($i\in \mathcal{A}$), maps $U,F$, block length $t$.
\State Set $W=0$ and $\lambda_i=0$ for $i\in\mathcal A$.
\For{$s=1,\ldots,t$}
\State Set $I=\{i\in\mathcal A:\widetilde a_i^\top W\le0\}$.
\State If $I=\varnothing$, \Return $\frac{UF^{-1}W}{\|UF^{-1}W\|}$ if $W\ne0$, and $Ue_1$ otherwise.
\State Set $W\gets W+|I|^{-1}\sum_{i\in I}\widetilde a_i$. 
\State $\lambda_i \gets \lambda_i + 1/|I|$ for each $i\in I$.
\EndFor
\State Draw a uniform unit vector $g\in\mathbb R^r$ and form $V=\sum_{i\in\mathcal A}\lambda_i\operatorname{sign}(g^\top \widetilde a_i)\widetilde a_i$, where $\operatorname{sign}(0)=1$.
\State If  $\|W\|^{2}\le16t,\text{ and }\|V\|^{2}\ge256t$, \textbf{Rescale} by updating $F$ using \eqref{eq:rescale} and \Return acceptance. 
\State Otherwise, \Return rejection.
\end{algorithmic}
\end{algorithm}

In this section, we give the non-private maximum-support algorithm
in Algorithm \ref{alg:exact}. We use the following public parameters,
where $t$ is the block length, $h$ caps accepted rescalings, and
$N$ caps block attempts:
\begin{equation}
\begin{aligned}\theta & =\frac{\omega_{0}}{d}, & L & =\log\frac{2d}{\omega_{0}},\\
\ell & =\log\frac{8}{\beta}=O\left(\log\frac{1}{\beta}\right), & h & =\lceil100dL\rceil=O\left(d\log\frac{2d}{\omega_{0}}\right),\\
t & =2^{14}d=O(d), & N & =\lceil128(h+\ell)\rceil=O\left(d\log\frac{2d}{\omega_{0}}+\log\frac{1}{\beta}\right),\\
K_{{\rm up}} & =tN=O\left(d^{2}\log\frac{2d}{\omega_{0}}+d\log\frac{1}{\beta}\right).
\end{aligned}
\label{eq:caps}
\end{equation}
Algorithm \ref{alg:exact} alternates between filtering and blocks.
In a filtering pass it discards rows with $c_{i}=0$ and compresses
the search subspace using the rows with $q_{i}<\theta$. Lemma \ref{lem:exact-filter}
shows that these rows are tight for every feasible point. Thus, compression
does not remove any feasible point. The filtering pass is repeated
after each compression.

Within a block, Algorithm \ref{alg:exact-block} averages the rows
with nonpositive slack and adds their average to $W$. It also records
the weight $\lambda_{i}$ given to each row. If all active rows have
positive slack, the algorithm returns a solution. Otherwise, after
$t$ updates,
\[
W=\sum_{i\in\mathcal{A}}\lambda_{i}\widetilde{a}_{i},\qquad\sum_{i\in\mathcal{A}}\lambda_{i}=t.
\]
The algorithm draws a uniform unit vector $g$ and forms $V$ by choosing
the signs of these same rows so that their projections on $g$ are
nonnegative. In particular,
\[
g^{\top}V=\sum_{i\in\mathcal{A}}\lambda_{i}|g^{\top}\widetilde{a}_{i}|.
\]
Unlike the unsigned sum, these projections do not cancel. If the acceptance
test holds, rescaling increases the determinant of $R=F^{\top}F$
while preserving the feasibility invariant. Otherwise, we start another
block with the same maps.

\subsection{Analysis}

To analyze Algorithm \ref{alg:exact}, we select a set of feasible
witnesses (solutions that span $K$) that helps us control the working
length of every unit feasible point in $K$. The proof has two parts.
First we show that compression preserves $K\subseteq\operatorname{im}U$
and every witness has working length at most one. Then we show that
each completed block has a constant probability of accepting a rescaling,
and that each acceptance increases $\det R$ by a factor larger than
two. We upper bound the number of accepted rescalings by upper bounding
the We then upper bound the eigenvalues of $R$, and use these bounds
to upper bound the number of acceptances.
\begin{lem}
\label{lem:witness} Let $k=\dim\Span(K)$. There is a set of witnesses
$p_{1},\ldots,p_{k}\in K$ with $\|p_{j}\|\le1$ $\forall j$ such
that every $p\in K,\|p\|\le1$ can be written as
\[
p=\sum^{k}_{j=1}\gamma_{j}p_{j},\qquad|\gamma_{j}|\le1\quad(j\in[k]).
\]
Consequently, for any $U\in\R^{d\times r}$ with $U^{\top}U=I_{r}$
and $K\subseteq\im U$, and any invertible $F\in\R^{r\times r}$:

If $\|FU^{\top}p_{j}\|\le1$ for all $j\in\{1,\ldots,k\}$, then $\|FU^{\top}p\|\le d$
for every $p\in K$ with $\|p\|\le1.$
\end{lem}
\begin{proof}
If $k=0$, take the empty list and use $K=\{0\}$. 

For $k>0$, fix orthonormal coordinates on $\Span(K)$ and choose
the $k$ columns $p_{j}$ to maximize the absolute determinant among
columns from $K$ of norm at most one. The maximum exists by compactness
and is positive because $K$ spans this space. 

Given $p\in K$ with $\|p\|\le1$, write $p=\sum^{k}_{\ell=1}\gamma_{\ell}p_{\ell}$.
By linearity of determinant, for any column $j$,
\begin{align*}
\det[p_{1},\ldots,p_{j-1},p,p_{j+1},\ldots,p_{k}] & =\sum^{k}_{\ell=1}\gamma_{\ell}\det[p_{1},\ldots,p_{j-1},p_{\ell},p_{j+1},\ldots,p_{k}]\\
 & =\gamma_{j}\det[p_{1},\ldots,p_{k}].
\end{align*}
Taking absolute values and using maximality of the chosen columns
gives 
\[
|\gamma_{j}|\cdot|\det[p_{1},\ldots,p_{k}]|=|\det[p_{1},\ldots,p_{j-1},p,p_{j+1},\ldots,p_{k}]|\le|\det[p_{1},\ldots,p_{k}]|.
\]
Dividing by the positive absolute determinant gives $|\gamma_{j}|\le1$,
so 
\[
\|FU^{\top}p\|\le\sum^{k}_{j=1}|\gamma_{j}|\|FU^{\top}p_{j}\|\le k\le d.
\]
\end{proof}

Lemma \ref{lem:witness} allows us to test whether individual rows
are tight without examining every feasible point. Combining its bound
on the working length of each unit-ball feasible point with the width
assumption shows that every row in $T^{*}$ has $q_{i}\ge\theta=\omega_{0}/d$.
Thus a row with $q_{i}<\theta$ must be tight everywhere on $K$,
not just at the current iterate.
\begin{lem}
\label{lem:exact-filter}Let $p_{1},\ldots,p_{k}\in K$ be the set
of witnesses in Lemma \ref{lem:witness}. If $\|FU^{\top}p_{j}\|\le1$
for every $j$ and \eqref{eq:margin-lower-bound} holds and $K\subseteq\im U$,
then every row $i\in B$ discarded from the active set $\mathcal{A}$
in the Filtering step of Algorithm \ref{alg:exact} is tight, i.e.,
satisfies $a^{\top}_{i}p=0$ for every $p\in K$. 
\end{lem}
\begin{proof}
Let $c_{i}$ be defined in \eqref{eq:coords}. If $c_{i}=0$, then
$a^{\top}_{i}p=c^{\top}_{i}U^{\top}p=0$ on $K$. Otherwise, for $p\in K$
of norm at most one, 
\[
a^{\top}_{i}p=(F^{-\top}c_{i})^{\top}FU^{\top}p\le\|FU^{\top}p\|\|F^{-\top}c_{i}\|\le d\|F^{-\top}c_{i}\|.
\]
The last inequality is due to Lemma \ref{lem:witness}. Assume by
contradiction that $i\in T^{*}$, \eqref{eq:margin-lower-bound} yields
\[
\omega_{0}\|c_{i}\|\le\omega_{0}\|a_{i}\|\le\max_{p\in K,\ \|p\|\le1}a^{\top}_{i}p\le d\|F^{-\top}c_{i}\|.
\]
Dividing by $d\|c_{i}\|$ gives $q_{i}\ge\theta$. But the filtered
row has $q_{i}<\theta$. This gives $a^{\top}_{i}p=0$ for every $p\in K$.
\end{proof}

The filtering argument in Lemma \ref{lem:exact-filter} assumes that
no feasible point is removed and that the witness lengths are bounded.
We now establish these conditions inductively: compression preserves
the working length of every feasible point, while rescaling compensates
for the expansion along $V$ by contraction along $W$ on each witness.
\begin{lem}
\label{lem:exact-invariant}Assume \eqref{eq:margin-lower-bound}.
Let $p_{1},\ldots,p_{k}$ be the witnesses from Lemma \ref{lem:witness}.
Algorithm \ref{alg:exact} maintains the following invariant:
\[
K\subseteq\im U,\qquad\|FU^{\top}p_{j}\|\le1\quad(1\le j\le k).
\]
\end{lem}
\begin{proof}
We prove the two conditions by induction over changes to the coordinate
maps. Initially $U=F=I_{d}$, so $K\subseteq\im U$ and $\|FU^{\top}p_{j}\|=\|p_{j}\|\le1$.

\textit{Compression.} Assume the invariant holds before compression.
Lemma \ref{lem:exact-filter} gives $a^{\top}_{i}p=0$ for every $p\in K$
and every row $i$ in the batch $B$. Hence $K\subseteq\im U\cap S^{\perp}$,
where $S=\Span\{a_{i}:i\in B\}$. Equation \eqref{eq:compression-preserves}
preserves $K\subseteq\im U^{+}$ and the working length of each witness.

\textit{Rescaling.} For any witness write $y=FU^{\top}p_{j}$. Because
$p_{j}\in K$, we have $\widetilde{a}^{\top}_{i}y\ge0$ for all $i\in\mathcal{A}$.
The block has $W=\sum_{i\in\mathcal{A}}\lambda_{i}\widetilde{a}_{i}$
and $V=\sum_{i\in\mathcal{A}}\lambda_{i}\operatorname{sign}(g^{\top}\widetilde{a}_{i})\widetilde{a}_{i}$.
Thus $|V^{\top}y|\le\sum_{i\in\mathcal{A}}\lambda_{i}\widetilde{a}^{\top}_{i}y=W^{\top}y$.
Since $U$ stays fixed, \eqref{eq:rescale} gives
\begin{align*}
\|F^{+}U^{\top}p_{j}\|^{2} & =y^{\top}Qy=\frac{\|y\|^{2}+\alpha(V^{\top}y)^{2}-2\alpha(W^{\top}y)^{2}}{1+2\alpha t/d}\\
 & \le\frac{\|y\|^{2}}{1+2\alpha t/d}\le\|y\|^{2}.
\end{align*}
Rejection leaves the coordinate maps fixed. These cases cover all
changes to the coordinate maps and complete the induction.
\end{proof}

With the feasibility invariant established, we next show that the
rows collected in a block provide a direction for rescaling. Unlike
the unsigned sum, whose terms can cancel, the signed sum has nonnegative
projections onto the random direction $g$. The following lemma shows
that its norm is at least a constant multiple of $t/\sqrt{r}$ with
constant probability.
\begin{lem}
\label{lem:signed-progress}Let $1\le r\le d$. Let $\widetilde{a}_{i}\in\R^{r}$
be unit vectors and $\lambda_{i}\ge0$ with $\sum_{i\in\mathcal{A}}\lambda_{i}=t$
with $t=2^{14}d$. For a uniform unit vector $g$ and $V=\sum_{i\in\mathcal{A}}\lambda_{i}\operatorname{sign}(g^{\top}\widetilde{a}_{i})\widetilde{a}_{i}$,
we have $\Pr[\|V\|\ge17\sqrt{t}]\ge1/12$.
\end{lem}
\begin{proof}
First we compute the moment of $g$. Notice that, for a fixed unit
vector $\widetilde{a}_{i}$, rotational symmetry makes $g^{\top}\widetilde{a}_{i}$
have the same distribution as a coordinate $g_{1}$ of a uniform unit
vector. By symmetry $r\E\left[g^{2}_{1}\right]=\E\left[\sum^{r}_{j=1}g^{2}_{j}\right]=1$.
When $r\ge2$, symmetry under rotation gives $\frac{g_{1}+g_{2}}{\sqrt{2}}$
having the same distribution as $g_{1}$ which gives 
\[
\E\left[g^{4}_{1}\right]=\tfrac{1}{4}\E\left[(g_{1}+g_{2})^{4}\right]=\tfrac{1}{2}\E\left[g^{4}_{1}\right]+\tfrac{3}{2}\E\left[g^{2}_{1}g^{2}_{2}\right],
\]
so $\E\left[g^{4}_{1}\right]=3\E\left[g^{2}_{1}g^{2}_{2}\right]$.
Using $1=\E\left[(\sum_{j}g^{2}_{j})^{2}\right]=r\E\left[g^{4}_{1}\right]+r(r-1)\E\left[g^{2}_{1}g^{2}_{2}\right]$
now gives $\E\left[g^{4}_{1}\right]=3/[r(r+2)]$. For $r=1$ the same
second and fourth moment formulas follow from $g_{1}\in\{-1,1\}$. 

Using Hölder's inequality we have, 
\[
\E\left[|g^{\top}\widetilde{a}_{i}|\right]\ge\frac{(\E\left[(g^{\top}\widetilde{a}_{i})^{2}\right])^{3/2}}{(\E\left[(g^{\top}\widetilde{a}_{i})^{4}\right])^{1/2}}=\frac{\left(\E\left[g^{2}_{1}\right]\right)^{3/2}}{(\E\left[g^{4}_{1}\right])^{1/2}}\ge\frac{\left(1/r\right)^{3/2}}{\left(3/r^{2}\right)^{1/2}}=\frac{1}{\sqrt{3r}}.
\]
For $Z=g^{\top}V=\sum_{i\in\mathcal{A}}\lambda_{i}|g^{\top}\widetilde{a}_{i}|$,
we then have
\begin{align*}
\E\left[Z\right] & \ge\frac{1}{\sqrt{3r}}\sum_{i\in\mathcal{A}}\lambda_{i}=\frac{t}{\sqrt{3r}},\\
\E\left[Z^{2}\right] & \le t\sum_{i\in\mathcal{A}}\lambda_{i}\E\left[(g^{\top}\widetilde{a}_{i})^{2}\right]=\frac{t^{2}}{r}.
\end{align*}
For the second moment, we used Cauchy--Schwarz with the nonnegative
weights:
\[
Z^{2}=\left(\sum_{i}\lambda_{i}|g^{\top}\widetilde{a}_{i}|\right)^{2}\le\left(\sum_{i}\lambda_{i}\right)\left(\sum_{i}\lambda_{i}(g^{\top}\widetilde{a}_{i})^{2}\right).
\]
Since $Z\ge0$, by Paley--Zygmund inequality,
\begin{align*}
\Pr\left[Z\ge\frac{\E\left[Z\right]}{2}\right] & \ge\frac{(\E\left[Z\right])^{2}}{4\E\left[Z^{2}\right]}\ge\frac{\left(\frac{t}{\sqrt{3r}}\right)^{2}}{4\cdot\frac{t^{2}}{r}}=\frac{1}{12}
\end{align*}
Thus with probability at least $1/12$, $\|V\|\ge Z\ge\frac{t}{2\sqrt{3r}}\ge17\sqrt{t}$
by $r\le d$ and $t=2^{14}d$.
\end{proof}

Lemma \ref{lem:signed-progress} bounds the signed sum from below.
To pass the acceptance test, we also need the unsigned sum to remain
small. Since each Perceptron update selects rows with nonpositive
inner product with the current iterate, $\|W\|^{2}$ increases by
at most one per step. Together, these bounds imply that a block either
returns a solution or accepts a rescaling with probability at least
$1/12$.
\begin{lem}
\label{lem:exact-attempt}Conditional on the history, Algorithm \ref{alg:exact-block}
returns a point or accepts a rescaling with probability at least $1/12$.
\end{lem}
\begin{proof}
If an attempt does not return early, a step with $I\ne\varnothing$
uses $u=|I|^{-1}\sum_{i\in I}\widetilde{a}_{i}$. The choice of $I$
and the unit norms give $W^{\top}u\le0$ and $\|u\|\le1$. Therefore
\[
\|W+u\|^{2}=\|W\|^{2}+2W^{\top}u+\|u\|^{2}\le\|W\|^{2}+1.
\]
After $t$ steps $\|W\|^{2}\le t$ and $\sum_{i\in\mathcal{A}}\lambda_{i}=t$.
By Lemma \ref{lem:signed-progress}, $\|V\|\ge17\sqrt{t}$ with probability
at least $1/12$. On this event both inequalities in \eqref{eq:accept}
hold. In particular, conditional on any starting state, the probability
of return or acceptance in an attempt is at least $1/12$.
\end{proof}

Lemma \ref{lem:exact-attempt} guarantees a constant probability of
progress. We next bound how many accepted rescalings can occur. Each
acceptance increases $\det R$, but compression may decrease it by
dropping dimensions. We therefore use the potential $r\log\Lambda-\log\det R$,
which does not increase at compression. A bound $R\preceq\Lambda I_{r}$
suffices to control the total number of acceptances.
\begin{lem}
\label{lem:det-progress}During the algorithm, every block satisfying
the acceptance test \eqref{eq:accept} has $Q\succ0$ and $\det Q>2$.
Suppose $R=F^{\top}F\preceq\Lambda I_{r}$ throughout a run for some
$\Lambda\ge1$. Then the number of accepted rescalings is at most
$d\log\Lambda/\log2$.
\end{lem}
\begin{proof}
By \eqref{eq:accept} and $\alpha=1/(64t)$, we have $2\alpha WW^{\top}\preceq I_{r}/2$.
Hence the numerator in \eqref{eq:rescale} is positive definite. Let
$Q_{1}=I_{r}+\alpha VV^{\top}$, so $Q^{-1}_{1}\preceq I_{r}$. The
rank-one determinant identity gives
\begin{align*}
\det Q & =\frac{\det Q_{1}\,(1-2\alpha W^{\top}Q^{-1}_{1}W)}{(1+2\alpha t/d)^{r}}\\
 & \ge\frac{(1+\alpha\|V\|^{2})(1-2\alpha\|W\|^{2})}{(1+2\alpha t/d)^{r}}\ge\frac{\left(1+\frac{256t}{64t}\right)\left(1-\frac{32t}{64t}\right)}{e^{1/32}}>2.
\end{align*}
The last bound uses $\|V\|^{2}\ge256t$, $\|W\|^{2}\le16t$, and $r\le d$.

Consider the potential $r\log\Lambda-\log\det R$. It is nonnegative
and starts at $d\log\Lambda$ since $R=I_{d}$. If a compression drops
$b$ dimensions, $P^{\top}RP$ is the restriction of the quadratic
form $z^{\top}Rz$ to the $(r-b)$-dimensional subspace $\im P$.
By eigenvalue interlacing, if $\mu_{1}\ge\dots\ge\mu_{r-b}$ are the
eigenvalues of this restriction, then $\mu_{j}\ge\lambda_{j+b}(R)$.
Hence
\[
\det R^{+}=\det(P^{\top}RP)\ge\prod^{r}_{i=b+1}\lambda_{i}(R)=\frac{\det R}{\prod^{b}_{i=1}\lambda_{i}(R)}\ge\frac{\det R}{\Lambda^{b}},
\]
where the eigenvalues of $R$ are in decreasing order and the empty
determinant is $1$. Hence 
\begin{align*}
(r-b)\log\Lambda-\log\det R^{+} & \le r\log\Lambda-\log\det R.
\end{align*}
Hence compression cannot increase the potential. 

For an accepted rescaling, we have 
\begin{align*}
R^{+} & =F^{+\top}F^{+}=F^{\top}QF.
\end{align*}
Hence 
\begin{align*}
r\log\Lambda-\log\det R^{+} & =r\log\Lambda-\log\det R-\log\det Q\\
 & \le r\log\Lambda-\log\det R-\log2.
\end{align*}
Rejected blocks leave the potential fixed. Hence the number of accepted
rescalings, assuming $R=F^{\top}F\preceq\Lambda I_{r}$ throughout
is at most $d\log\Lambda/\log2$.
\end{proof}

It remains to establish the upper bound $R\preceq\Lambda I_{r}$ needed
by Lemma \ref{lem:det-progress}. Filtering ensures that active rows
satisfy $q_{i}\ge\theta$, so their contributions to the signed sum
in the original coordinates are bounded. This limits the trace increase
in each rescaling, while compression only decreases the trace. Bounding
the trace then bounds every eigenvalue of $R$.
\begin{lem}
\label{lem:rescaling}At every stage $R=F^{\top}F\preceq e^{30L}I_{r}$,
where $L=\log\frac{2d}{\omega_{0}}$, and the algorithm cannot reach
$h$ accepted rescalings.
\end{lem}
\begin{proof}
Note that at the start of a block each active row satisfies $q_{i}\ge\theta$,
giving $\|F^{\top}\widetilde{a}_{i}\|=1/q_{i}\le1/\theta$. Each update
adds total weight one. Hence on every completed block 
\begin{align*}
\|F^{\top}V\| & \le\frac{1}{\theta}\sum_{i\in\mathcal{A}}\lambda_{i}=\frac{t}{\theta}.
\end{align*}
Taking the trace of $F^{\top}QF$, dropping the negative term and
using the denominator in \eqref{eq:rescale} gives
\[
\tr R^{+}\le\tr R+\alpha\|F^{\top}V\|^{2}\le\tr R+\frac{t}{64\theta^{2}}.
\]
At a compression,
\begin{align*}
\tr R^{+} & =\tr(P^{\top}RP)=\tr(RPP^{\top})\le\tr R
\end{align*}
The algorithm stops at the $h$-th acceptance; therefore, after $h$
acceptances, $\tr R\le d+\frac{ht}{64\theta^{2}}$. Using $h\le102dL$,
$t=2^{14}d$, and $\theta=\omega_{0}/d$, we obtain
\[
d+\frac{ht}{64\theta^{2}}\le d+26112L\frac{d^{4}}{\omega^{2}_{0}}\le2^{15}e^{5L}\le e^{20L}.
\]
Here $d\le\frac{d}{\omega_{0}}\le e^{L}$, $\frac{d^{4}}{\omega^{2}_{0}}\le e^{4L}$,
$L\le e^{L}$, and $L\ge\log2$. Because $R\succeq0$, it follows
that its largest eigenvalue is at most $\tr R\le e^{20L}$, hence
$R\preceq e^{30L}I_{r}$. Applying Lemma \ref{lem:det-progress} with
$\Lambda=e^{30L}$ bounds the number of acceptances by $30dL/\log2<h$.
\end{proof}

We have bounded the number of acceptances, but rejected blocks can
still delay termination. Lemma \ref{lem:exact-attempt} gives a lower
bound on the conditional probability of each successful attempt. The
next lemma shows that, after $N$ attempts, obtaining fewer than $h$
successes is unlikely without requiring independence between attempts.
\begin{lem}
\label{lem:attempt-tail}Consider a run with at most $N$ block attempts.
Suppose each attempted block returns a point or accepts a rescaling
with conditional probability at least $1/32$ given its history. Then
the probability that all $N$ attempts finish with no return and fewer
than $h$ acceptances is at most $\beta/8$.
\end{lem}
\begin{proof}
Let $Y_{j}$ indicate that attempt $j$ returns a point or accepts
a rescaling. Set $Y_{j}=1$ for any skipped attempt. For the history
$\mathcal{F}_{j-1}$ before attempt $j$, 
\[
\E[e^{-Y_{j}}\mid\mathcal{F}_{j-1}]=1-(1-e^{-1})\Pr(Y_{j}=1\mid\mathcal{F}_{j-1})\le e^{-(1-e^{-1})/32}.
\]
 The bound holds for padded indices as well. Iterating the conditional
bound and applying Markov’s inequality gives 
\begin{align*}
\E[e^{-\sum^{N}_{j=1}Y_{j}}] & \le e^{-(1-e^{-1})N/32},\\
\Pr\!\left[\sum^{N}_{j=1}Y_{j}<h\right] & \le e^{h-(1-e^{-1})N/32}\le e^{-\ell}=\beta/8.
\end{align*}
 For the last inequality use $N\ge128(h+\ell)$. If all attempts run
and none returns a point, the sum counts exactly the accepted rescalings.
\end{proof}

We can now prove Theorem \ref{thm:exact} in two steps. Lemmas \ref{lem:exact-attempt}--\ref{lem:attempt-tail}
control termination. The invariant and filtering guarantee show that
any returned point is feasible and has positive slack on exactly the
rows in $T^{*}$.
\begin{proof}[Proof of Theorem \ref{thm:exact}]
We show that Algorithm \ref{alg:exact} returns a maximum-support
feasible point with probability at least $1-\beta$, with the stated
update and compression bounds. 
\begin{claim}
The probability of finishing $N$ block attempts without returning
a solution is at most $\beta/8$.
\end{claim}
\begin{proof}
By Lemma \ref{lem:exact-attempt}, the exact block returns a point
or accepts with conditional probability at least $1/12\ge1/32$. Lemma
\ref{lem:rescaling} rules out $h$ acceptances. Hence the event in
the claim has probability at most $\beta/8$ by Lemma \ref{lem:attempt-tail}.
\end{proof}

\begin{claim}
Every returned point $p$ is feasible and has positive slack exactly
on $T^{*}$, i.e., $a^{\top}_{i}p>0$ for all $i\in T^{*}$. It is
a unit vector when $K\ne\{0\}$, and is zero when $K=\{0\}$.
\end{claim}
\begin{proof}
Lemma \ref{lem:exact-invariant} verifies the hypotheses of Lemma
\ref{lem:witness} and Lemma \ref{lem:exact-filter} at every filter.
We then have $K\subseteq\im U$ and every row removed by a filter
is tight on $K$. Thus all rows in $T^{*}$ remain active. 

If $r=0$ then $K\subseteq\im U=\{0\}$. In this case the algorithm
returns zero and $T^{*}=\varnothing$.

Otherwise, the algorithm returns a solution when $I=\varnothing$
in Algorithm \ref{alg:exact-block}. If $W\ne0$, \eqref{eq:coords}
gives for all $i\in\mathcal{A}$
\[
a^{\top}_{i}\frac{UF^{-1}W}{\|UF^{-1}W\|}=\frac{\|F^{-\top}c_{i}\|}{\|UF^{-1}W\|}\widetilde{a}^{\top}_{i}W>0.
\]
For a discarded row $i$, the search space becomes orthogonal to $a_{i}$
either because $c_{i}=0$ when the row is removed or by the compression
update \eqref{eq:compress}. All later search subspaces are contained
in this space. Hence the returned point $p$ satisfies $a^{\top}_{i}p=0$.

If $W=0$, then $I=\mathcal{A}$, so $I=\varnothing$ implies that
$T^{*}=\varnothing$ and all rows vanish on $Ue_{1}$. In both cases
the output is a feasible unit vector and satisfies $a^{\top}_{i}p>0$
for every $i\in T^{*}$. For a feasible point, positive slack implies
membership in $T^{*}$ by definition. Thus the support is exactly
$T^{*}$, and a unit-vector return is impossible when $K=\{0\}$.
\end{proof}

From Claim 1 we have the algorithm returns a point with probability
at least $1-\beta/8\ge1-\beta$. By Claim 2 the point has the required
support. Therefore with probability at least $1-\beta$, the algorithm
outputs a feasible solution with the required support.

Now we look at the runtime. There are at most $tN$ updates. Each
compression acts on a nonempty batch $B$ containing a row with $U^{\top}a_{i}\ne0$.
Thus $\dim(U^{\top}S)\ge1$, so each compression strictly lowers the
search dimension. The dimension starts at $d$, which bounds the total
number of compressions by $d$.

Filtering. With $m$ active rows in dimension $r$, computing the
projections $c_{i}=U^{\top}a_{i}$ costs $O(mdr)$. Factor $F^{\top}$
once in $O(r^{3})$ time and solve for each transformed normal in
$O(r^{2})$ time per row. Norms, normalization, and the tests cost
$O(mr)$. Thus a pass costs $O(nd^{2}+d^{3})$. There is at most one
pass that exits the filtering loop per attempted block and one pass
per compression, for at most $N+d$ passes.

Block updates and rescaling. Each update scans the active rows and
forms their selected average and weight increments in $O(mr)$ time.
Summing over at most $tN$ updates gives $O(ndtN)$ work. A completed
block samples $g$ by normalizing $r$ independent standard Gaussians
and forms the signed sum in $O((m+1)r)$ time. Each acceptance forms
$Q$, computes its Cholesky factor, and multiplies by $F$ in $O(r^{3})$
time. These costs sum to $O(N(n+1)d+hd^{3})$. If a block returns
a point, the solve with $F$ and multiplication by $U$ take $O(d^{3})$
time even with a fresh factorization.

Compression. The projected rows $c_{i}$ for $i\in B$ are already
available. A full QR factorization with rank detection on their $r\times|B|$
matrix gives an orthonormal basis $P$ for the complement in $O(|B|r^{2}+r^{3})$
time. Forming $UP$ and $FP$ and factoring $FP$ as in \eqref{eq:compress}
cost $O(d^{3})$ time per compression. Each row enters at most one
compression batch, so $\sum|B|\le n$. With at most $d$ compressions,
their total cost is $O(nd^{2}+d^{4})$.

Total work. Summing the costs and using $t=O(d)$, $h\le N$, and
$N=O(dL+\log(1/\beta))$ gives
\[
O\!\left((N+d)(nd^{2}+d^{3})+nd\,tN\right)=O\!\left((nd^{2}+d^{3})\bigl(dL+\log(1/\beta)\bigr)\right).
\]
When $n\ge d$, this is $O(nd^{3}L+nd^{2}\log(1/\beta))$.
\end{proof}

\section{Algorithm for private homogeneous LPs}\label{sec:algorithm}

In this section, we give a private variant of Algorithm \ref{alg:exact}
and prove Theorem \ref{thm:main}. We use the private linear span
theorem of Kaplan, Mansour, Moran, Stemmer, and Tur~\cite[Theorem A]{span}.
\begin{thm}[Private linear span]
\label{thm:private-span}Let $\eps_{{\rm s}}\in(0,1)$ and $\delta_{{\rm s}}\in(0,1/2)$
be the privacy parameters for one span call. For a universal constant
$C_{F}$, define
\[
E_{{\rm span}}(\eps_{{\rm s}},\delta_{{\rm s}})=\left\lceil C_{F}\frac{d^{2}}{\eps_{{\rm s}}}\log\frac{d}{\delta_{{\rm s}}}\right\rceil .
\]
For a sequence $u_{1},\ldots,u_{m}\in\R^{d}$, there is an $(\eps_{{\rm s}},\delta_{{\rm s}})$-differentially
private algorithm that runs in polynomial time in the exact arithmetic
model under insertion or removal of one vector occurrence. With probability
at least $1-\delta_{{\rm s}}$, its output subspace $V$ satisfies
\[
V\subseteq\Span\{u_{1},\ldots,u_{m}\},\qquad\#\{i:u_{i}\notin V\}\le E_{{\rm span}}(\eps_{{\rm s}},\delta_{{\rm s}}).
\]
Repeated vectors are counted with multiplicity. The subspace is returned
through a canonical basis.
\end{thm}

\subsection{The private algorithm with a buffer tree}

We use the same public parameters as in \eqref{eq:caps}. The private
noise and clipping parameters are:
\begin{equation}
\begin{aligned}J & =\log\frac{100d(K_{{\rm up}}+d+1)}{\beta}=O\!\left(\log\frac{d\log(2d/\omega_{0})}{\beta}\right),\\
\sigma & =\frac{1}{100\sqrt{dJ}}=O\!\left(\frac{1}{\sqrt{d\log(d\log(2d/\omega_{0})/\beta)}}\right),\\
\nu & =\left\lceil \frac{32\sqrt{K_{{\rm up}}\log(4/\delta)}}{\eps\sigma}\right\rceil =O\!\left(\frac{d}{\eps}\sqrt{\left(d\log\frac{2d}{\omega_{0}}+\log\frac{1}{\beta}\right)\log\frac{d\log(2d/\omega_{0})}{\beta}\log\frac{1}{\delta}}\right).
\end{aligned}
\label{eq:noise}
\end{equation}

We privatize Algorithm \ref{alg:exact}. The outer loop of the private
algorithm is given in Algorithm \ref{alg:private}, and the private
version of each fixed block is given in Algorithm \ref{alg:block}.
At each submission, retain the submitted batch and release spans for
dyadic intervals ending at that submission. We use the following parameters
which specify the span releases and the buffer threshold.

\begin{align}
k_{F} & =\lceil\log_{2}(d+1)\rceil\nonumber \\
\eps_{F} & =\frac{\eps}{2k_{F}}, & \delta_{F} & =\min\left\{ \frac{\delta}{2ek_{F}},\frac{\beta}{16d}\right\} ,\label{eq:spanpar}\\
E_{F} & =E_{{\rm span}}(\eps_{F},\delta_{F}), & g_{F} & =\nu\sigma\sqrt{2\log\!\left(\frac{16(N+d+1)}{\beta}\right)}.\nonumber 
\end{align}

where $\nu,\sigma$ are the noise parameters given in \eqref{eq:noise}.

The filtering rule is unchanged from the non-private algorithm, but
the filtered rows are moved to a buffer $\mathcal{B}$ instead of
releasing their exact span. We release a noisy count $\widehat{b}$
and submit the buffer only when $\widehat{b}>2E_{F}+g_{F}$. On the
count accuracy event, a submission contains more than $2E_{F}$ occurrences.
If the span call succeeds, its output contains at least one row with
a nonzero projection onto the current search space. This guarantees
a dimension reduction. If the noisy count is at most the threshold,
the algorithm starts a fixed block instead.

\begin{algorithm}[H]
\caption{Private maximum-support Perceptron algorithm}\label{alg:private}

\begin{algorithmic}[1]
\Require Rows $a_i\in\mathbb R^d$, public $\omega_0,\eps,\delta,\beta$.
\State Set parameters as in \eqref{eq:caps}, \eqref{eq:noise} and \eqref{eq:spanpar}.
\State Initialize $r=d$, $U=F=I_d$, active set $\mathcal A=[n]$, buffer  $\mathcal B=\varnothing$, $j=0$.
\For{at most $N$ block attempts}
\Loop
\State Update $c_i$ for active rows and drop those with $c_i=0$. Compute $q_i,\widetilde a_i$ for the rest. Move all occurrences with $q_i<\theta$ from $\mathcal A$ to $\mathcal B$.
\State Release $\widehat b=|\mathcal B|+\nu\sigma Z_F$ with $Z_F\sim N(0,1)$. \label{line:buffer}
\State If {$\widehat b\le2E_F+g_F$}, \textbf{break} 
\State $j \gets j+1$. Submit $D_j=\mathcal B$  and empty $\mathcal B$.
\State Retain $D_j$ and obtain $S$ by Algorithm~\ref{alg:tree}.
\State If $U^\top S=\{0\}$, \Return failure. Otherwise \textbf{Compress} by \eqref{eq:compress}. If $r=0$, \Return $0$.
\EndLoop
\State Run Algorithm~\ref{alg:block}. If it finds a solution, \Return this solution. 
\State If this is the $h$th acceptance, \Return failure.
\EndFor
\State \Return failure.\end{algorithmic}
\end{algorithm}

Every row in the buffer satisfies $U^{\top}a_{i}\ne0$ at submission.
Indeed, rows with zero projection are discarded before buffering,
the search subspace does not change while the buffer accumulates,
and each compression empties the current buffer. Thus a successful
release containing any buffered row must have nonzero projection on
the current search space.

Within a private block, there are three types of releases: the count
of rows with nonpositive slack, the vector added to $W$, and the
signed sum at the end of the block. Instead of dividing by the private
count $m$ directly, we use
\[
m_{\nu}=\max\{m,\nu\},\qquad u=\frac{1}{m_{\nu}}\sum_{i\in I}\widetilde{a}_{i}.
\]
The denominator bounds the sensitivity of the average by $2/\nu$.
The algorithm stops when the noisy count is at most $2\nu$, since
on the count accuracy event the current point violates few active
rows. If the block completes, the noisy signed sum uses the accumulated
weights from the clipped updates. The acceptance test and rescaling
use only the released vectors.

\begin{algorithm}[H]
\caption{One private fixed block}\label{alg:block}

\begin{algorithmic}[1]
\Require Active rows $\widetilde a_i\in\mathbb R^r$, maps $U,F$, and parameters $t,\nu,\sigma$.
\State Set $W=0$ and $\lambda_i=0$ for $i\in\mathcal A$.\For{$s=1,\ldots,t$}
\State Set $I=\{i\in\mathcal A:\widetilde a_i^\top W\le0\}$ and $m=|I|$.
\State Release $\widehat m=m+\nu\sigma Z$ with $Z\sim N(0,1)$. \label{line:count}
\State If {$\widehat m\le2\nu$}, \Return $\frac{UF^{-1}W}{\|UF^{-1}W\|}$ if $W\ne0$, and $Ue_1$ otherwise.
\State Set $m_\nu=\max(m,\nu)$ and $u=m_\nu^{-1}\sum_{i\in I}\widetilde a_i$.
\State Draw $\eta\sim N(0,\sigma^2 I_r)$, release $u+\eta$, and add it to $W$. Add $1/m_\nu$ to $\lambda_i$ for each $i\in I$. \label{line:v-update}
\EndFor
\State Draw a public uniform unit vector $g\in\mathbb R^r$ and release $V=\sum_{i\in{\cal A}}\lambda_{i}\operatorname{sign}(g^{\top}\widetilde a_{i})\widetilde a_{i}+\xi$ where $\xi \sim N(0,t\sigma^{2}I_{r})$. \label{line:signed-sum}
\State If \eqref{eq:accept} holds, update $F$ by \eqref{eq:rescale} and Return acceptance. Otherwise, \Return rejection.
\end{algorithmic}
\end{algorithm}

At each submission, Algorithm \ref{alg:tree} releases one private
span for each completed dyadic interval of batches ending at that
submission and returns their sum for compression.

For each level $a$, we group batches into disjoint intervals of length
$2^{a}$. For example, after six submissions (assuming $d\ge6$),
the prefix is covered by the two groups
\[
(D_{1}\uplus D_{2}\uplus D_{3}\uplus D_{4}),\qquad(D_{5}\uplus D_{6}).
\]
The first span was released at submission four and the second at submission
six. Earlier spans have already been used for compression. Hence only
the rows missed by these two spans can remain uncovered, rather than
the rows missed by all six individual releases. Each occurrence appears
in at most one group per level, which also bounds its privacy cost.

\begin{algorithm}[H]
\caption{Span releases at submission $j$}\label{alg:tree}

\begin{algorithmic}[1]
\Require Submitted multisets $D_1,\ldots,D_j$ and parameters from \eqref{eq:spanpar}.
\For{$0\le a<k_F$ such that $2^a\mid j$}
\State Release $S_a$ by Theorem~\ref{thm:private-span} on $D_{j-2^a+1}\uplus\cdots\uplus D_j$ with $(\eps_F,\delta_F)$.
\EndFor
\State \Return $S=\sum_{a:\,0\le a<k_F,\ 2^a\mid j} S_a$.
\end{algorithmic}
\end{algorithm}

Here $\uplus$ preserves multiplicities. The dyadic partition of any
submitted prefix uses at most $k_{F}$ intervals. Lemma \ref{lem:buffer}
bounds the number of submitted occurrences left uncovered by $k_{F}E_{F}$.
All basis choices and Cholesky factors use fixed conventions.

\subsection{Analysis of the private algorithm}

\subsubsection{Privacy analysis}

\label{sec:privacy}

We start by upper bounding the number of releases on every execution
of the algorithm.
\begin{lem}
\label{lem:private-caps}In Algorithm \ref{alg:private}, there are
at most $N$ block attempts, $tN$ noisy vector updates, $d$ submissions,
and $N+d+1$ noisy buffer counts.
\end{lem}
\begin{proof}
The outer loop allows at most $N$ block attempts, each with at most
$t$ updates. A submission either drops the search dimension by at
least one or terminates the run. Since a submission starts with $r\ge1$
and $r$ starts at $d$, there are at most $d$ submissions, including
a submission that causes failure. Each buffer count either triggers
a submission or starts a block. This gives at most $N+d$ counts,
which is bounded by $N+d+1$.
\end{proof}

The transcript consists of noisy counts, noisy vectors, individual
span releases, and public randomness. Fixing the transcript before
a call determines the coordinate maps, iterates, and earlier stopping
and submission decisions. Consequently, every common row is subject
to identical tests on neighboring inputs. We first bound the sensitivity
of each Gaussian release: a single average can gain or lose one row,
whereas the signed sum combines the contributions of all $t$ updates.
We then bound the privacy cost of the span calls and compose the two
types of releases.
\begin{lem}
\label{lem:private-gaussian}Fix the transcript before a Gaussian
release. The sensitivities of a count (Algorithm \ref{alg:private},
Line  \ref{line:buffer} and Algorithm \ref{alg:block}, Line \ref{line:count}),
vector update (Algorithm \ref{alg:block}, Line \ref{line:v-update}),
and signed sum (Algorithm \ref{alg:block}, Line \ref{line:signed-sum})
are at most $1$, $2/\nu$, and $2t/\nu$, respectively. If the two
means of a Gaussian release are $\mu,\mu'$ and its variance per coordinate
is $\sigma^{2}_{G}$, then the corresponding values of $\rho_{*}=\|\mu-\mu'\|^{2}/(2\sigma^{2}_{G})$
are at most, respectively,
\[
\frac{1}{2\nu^{2}\sigma^{2}},\qquad\frac{2}{\nu^{2}\sigma^{2}},\qquad\text{and }\qquad\frac{2t}{\nu^{2}\sigma^{2}}.
\]
\end{lem}
\begin{proof}
Fix the previous transcript and neighboring inputs $A,A'$, where
$A'$ contains one extra row. The released spans and vectors determine
$U,F,W$, and the released counts determine when batches are submitted
and blocks end. For a common row $a_{i}$, its projection $U^{\top}a_{i}$,
its filtering test $q_{i}<\theta$, and its update test $\widetilde{a}^{\top}_{i}W\le0$
have the same values on the two inputs. By induction over the filtering,
submission, and update steps, every common row is in the same active
set, buffer, or submitted batch and belongs to the same update sets.
In particular, for the active count $m$ and buffer count $|\mathcal{B}|$,
\[
|m(A')-m(A)|\le1,\qquad\big||\mathcal{B}(A')|-|\mathcal{B}(A)|\big|\le1.
\]

For a vector update (Algorithm \ref{alg:block}, Line \ref{line:v-update}),
let $s$ be the sum of the vectors in the update set before adding
the extra row, and let $\widetilde{a}$ be the vector for the extra
row if it belongs to this set. Set $m_{\nu}=\max\{m,\nu\}$ and $m'_{\nu}=\max\{m+1,\nu\}$.
Since $\|\widetilde{a}\|\le1,\quad\|s\|\le m\le m_{\nu},\quad0\le m'_{\nu}-m_{\nu}\le1$,
we have 
\[
\left\Vert \frac{s+\widetilde{a}}{m'_{\nu}}-\frac{s}{m_{\nu}}\right\Vert \le\frac{\|\widetilde{a}\|}{m'_{\nu}}+\frac{(m'_{\nu}-m_{\nu})\|s\|}{m_{\nu}m'_{\nu}}\le\frac{2}{\nu}.
\]
If the extra row is not in the update set, the vector is unchanged.

For the signed sum (Algorithm \ref{alg:block}, Line \ref{line:signed-sum}),
let $I_{s}$ be the update set at step $s$ of the block. The individual
weights $\lambda_{i}$ are internal to the algorithm and are never
released. They can differ across neighboring inputs because the clipped
denominators can differ, even for common rows. To account for this,
write the weighted signed sum as a sum over the individual updates:
\[
v=\sum^{t}_{s=1}\frac{\sum_{i\in I_{s}}\operatorname{sign}(g^{\top}\widetilde{a}_{i})\widetilde{a}_{i}}{\max\{|I_{s}|,\nu\}}.
\]
Here the public vector $g$ and the iterates are fixed by the earlier
releases. Since $\|\operatorname{sign}(g^{\top}\widetilde{a}_{i})\widetilde{a}_{i}\|\le1$,
each summand has sensitivity at most $2/\nu$ by the same calculation.
Thus 
\[
\|v(A')-v(A)\|\le\sum^{t}_{s=1}\frac{2}{\nu}=\frac{2t}{\nu}.
\]
The variances per coordinate of the count, vector update, and signed
sum are $\nu^{2}\sigma^{2}$, $\sigma^{2}$, and $t\sigma^{2}$, respectively.
Substituting the sensitivity bounds into $\rho_{*}=\|\mu-\mu'\|^{2}/(2\sigma^{2}_{G})$
gives the stated bounds.
\end{proof}

For span releases, a row occurrence may appear in several calls because
lower-level batches are reused in larger groups. The binary tree nevertheless
limits how many calls depend on that occurrence: at each level, the
submitted groups are disjoint. This allows us to allocate the span
privacy budget according to the number of levels rather than the total
number of submissions.
\begin{lem}
\label{lem:one-span-level}Fix the transcript before a span call in
Algorithm \ref{alg:tree}. If its input changes by the addition or
removal of a row, the call is $(\eps_{F},\delta_{F})$-differentially
private; otherwise its output distribution is unchanged. For any neighboring
inputs, at most $k_{F}$ span calls have different inputs along any
fixed transcript.
\end{lem}
\begin{proof}
Given the same earlier releases, the matrices $U,F$ and the submission
decisions are the same for both inputs. Each common row follows the
same test
\[
q_{i}=\frac{\|F^{-\top}U^{\top}a_{i}\|}{\|U^{\top}a_{i}\|}<\theta
\]
when $U^{\top}a_{i}\ne0$, and hence is assigned to the same batch.
The extra row belongs to at most one submitted batch. At level $a$,
the groups of $2^{a}$ consecutive batches are disjoint. If $\mathcal{D},\mathcal{D}'$
denote the input multisets to the current call, then $\mathcal{D}=\mathcal{D}'$
or $\mathcal{D},\mathcal{D}'$ differ by one occurrence. The privacy
guarantee follows from Theorem \ref{thm:private-span}. There is at
most one affected call per level, hence at most $k_{F}$ affected
calls in total. Returning the sum of the released spans is post-processing.
\end{proof}

We now compose the two types of private releases. Instead of using
advanced composition, we directly analyze the privacy loss which saves
us a factor $\sqrt{\log1/\delta}$ in the utility bound. Since the
Gaussian calls and span calls are interleaved, we analyze the privacy
loss by first changing only the Gaussian calls from $A$ to $A'$,
and then changing only the span calls.
\begin{lem}
\label{lem:privacy}For every input, the algorithm is $(\eps,\delta)$-differentially
private under insertion or removal of one row.
\end{lem}
\begin{proof}
Fix ordered neighboring inputs $A,A'$. Sample and fix the input-independent
public randomness as follows: independently sample a standard Gaussian
vector in $\R^{d}$ for each attempt, and obtain the public unit direction
$g$ by normalizing its first $r$ coordinates when the transcript
specifies the dimension $r$ (with a fixed unit vector if the coordinates
vanish). Pad stopped executions with a fixed symbol up to a common
public length. Let $T=(T_{j})_{j}$ denote the transcript of the releases
and $T_{<j}$ the earlier transcript.

Let $P_{A},P_{A'}$ be the transcript distributions under $A,A'$,
respectively. Define $P_{*}$ as the distribution of $T$ obtained
by sampling $T_{1},T_{2},\ldots$ successively as follows. For every
fixed earlier transcript $T_{<j}=\tau$ and measurable output event
$B$, use the conditional distribution
\[
P_{*}(T_{j}\in B\mid T_{<j}=\tau)=\begin{cases}
P_{A'}(T_{j}\in B\mid T_{<j}=\tau), & \text{Gaussian call},\\
P_{A}(T_{j}\in B\mid T_{<j}=\tau), & \text{span call},\\
\mathbf{1}_{\{\bot\in B\}}, & \text{padding}.
\end{cases}
\]
For Gaussian and span calls, the right-hand sides are defined by running
the current call on the indicated input with the earlier transcript
fixed at $\tau$. The transcript determines the type of call, its
dimension, and the coordinate maps, even when the transcript has zero
probability under one of the input distributions. These conditional
distributions uniquely specify the joint law $P_{*}$.

\textit{Gaussian releases.} For a fixed earlier transcript, let $f_{j}(\cdot\mid T_{<j}),f'_{j}(\cdot\mid T_{<j})$
denote the conditional Gaussian densities under $A,A'$. Since the
span releases and padding have identical conditional distributions
under $P_{A},P_{*}$, they cancel in the likelihood ratio. For a transcript
drawn under $P_{A}$, its privacy loss relative to $P_{*}$ is
\[
L_{G}=\sum_{j}L_{G,j},
\]
where $L_{G,j}=\log\frac{f_{j}(T_{j}\mid T_{<j})}{f'_{j}(T_{j}\mid T_{<j})}$
at Gaussian calls, and $L_{G,j}=0$ at other calls. This follows by
multiplying conditional probabilities or densities; the Gaussian densities
are everywhere positive, so the ratio is defined on transcripts drawn
under $P_{A}$.

Let $\rho_{j}$ be the appropriate upper bound on $\|\mu-\mu'\|^{2}/(2\sigma^{2}_{G})$
from Lemma \ref{lem:private-gaussian} for release $j$, and set $\rho_{j}=0$
at other releases. By Lemma \ref{lem:private-caps}, along every transcript,
\[
\begin{aligned}\sum_{j}\rho_{j} & \le\frac{tN+(N+d+1)}{2\nu^{2}\sigma^{2}}+\frac{2tN}{\nu^{2}\sigma^{2}}+\frac{2tN}{\nu^{2}\sigma^{2}}\le\frac{5tN}{\nu^{2}\sigma^{2}}=:\rho\le\frac{\eps^{2}}{64\log(4/\delta)},\end{aligned}
\]
where the final inequality follows from \eqref{eq:noise}. Applying
\eqref{eq:gaussian-moment} to a single release gives, for $\lambda>0$,
\[
\E_{A}[e^{\lambda L_{G,j}-\lambda(\lambda+1)\rho_{j}}\mid T_{<j}]\le1.
\]
By iterated expectation and $\sum_{j}\rho_{j}\le\rho$, 
\[
\E_{A}[e^{\lambda L_{G}-\lambda(\lambda+1)\sum_{j}\rho_{j}}]\le1,\qquad\E_{A}[e^{\lambda L_{G}}]\le e^{\lambda(\lambda+1)\rho}.
\]
Taking $\lambda=\sqrt{\log(2/\delta)/\rho}$ and applying Markov’s
inequality gives
\[
\begin{aligned}\Pr_{A}[L_{G}>\rho+2\sqrt{\rho\log(2/\delta)}] & \le\frac{e^{\lambda(\lambda+1)\rho}}{e^{\lambda(2\lambda+1)\rho}}=e^{-\lambda^{2}\rho}=\frac{\delta}{2}.\end{aligned}
\]
Since $\rho+2\sqrt{\rho\log(2/\delta)}\le\eps/2$, we obtain 
\[
\Pr_{A}[L_{G}>\eps/2]\le\delta/2.
\]
On the remaining transcripts the likelihood ratio of $P_{A}$ to $P_{*}$
is at most $e^{\eps/2}$. Thus for every transcript event $\mathcal{E}$,
\begin{equation}
P_{A}(\mathcal{E})\le e^{\eps/2}P_{*}(\mathcal{E})+\delta/2.\label{eq:gaussian-transcript}
\end{equation}

\textit{Span releases.} Between $P_{*}$ and $P_{A'}$, the conditional
Gaussian laws are identical. By Lemma \ref{lem:one-span-level}, along
any transcript at most $k_{F}$ span calls have different inputs;
each such call is $(\eps_{F},\delta_{F})$-DP conditional on the earlier
transcript. A round generates common releases until the next affected
call (or termination), then executes that call; its common prefix
is sampled identically, so the round is $(\eps_{F},\delta_{F})$-DP.
Pad the rounds with common symbols if necessary, and generate the
remaining common releases as post-processing. Ordinary adaptive composition
gives
\begin{equation}
P_{*}(\mathcal{E})\le e^{k_{F}\eps_{F}}P_{A'}(\mathcal{E})+k_{F}\delta_{F}.\label{eq:span-transcript}
\end{equation}

\textit{Composition.} Combining \eqref{eq:gaussian-transcript} and
\eqref{eq:span-transcript}, we obtain
\[
\begin{aligned}P_{A}(\mathcal{E}) & \le e^{\eps/2}P_{*}(\mathcal{E})+\frac{\delta}{2}\\
 & \le e^{\eps/2+k_{F}\eps_{F}}P_{A'}(\mathcal{E})+e^{\eps/2}k_{F}\delta_{F}+\frac{\delta}{2}\\
 & \le e^{\eps}P_{A'}(\mathcal{E})+\delta,
\end{aligned}
\]
where the last inequality uses $k_{F}\eps_{F}=\eps/2$, $k_{F}\delta_{F}\le\delta/(2e)$
from \eqref{eq:spanpar} and $\eps\le1$. Averaging over the public
randomness gives the same bound. Since the ordered neighboring pair
was arbitrary, the transcript is $(\eps,\delta)$-DP, and so is the
returned point by post-processing.
\end{proof}

\subsubsection{Utility analysis}

\label{sec:utility}

The utility analysis follows the non-private proof in three steps.
First we control the Gaussian count and projection errors and prove
upper bounds on the number of acceptances and the eigenvalues of the
metric $R$. Next we prove that private compression preserves the
invariant in Lemma \ref{lem:exact-invariant}. Finally we bound the
constraint violations contributed by active rows, the current buffer,
and submitted rows not covered by the released spans. Combining these
bounds yields Theorem \ref{thm:main}.

For the first step, recall that $W$ is the noisy iterate and $w=\sum_{i}\lambda_{i}\widetilde{a}_{i}$
its noiseless sum; similarly, $V=v+\xi$ where $v=\sum_{i\in\mathcal{A}}\lambda_{i}\operatorname{sign}(g^{\top}\widetilde{a}_{i})\widetilde{a}_{i}$.
To establish the invariant, we control the projections of $W-w$ and
$V-v$ onto the witnesses, rather than their full norms. For Gaussian
noise, the projection onto a unit direction is typically much smaller
than the full noise norm. This allows a larger noise variance. We
also control the errors in the noisy active and buffer counts, which
determine when to return a point or submit a buffer.
\begin{lem}
\label{lem:accuracy} With probability at least $1-\beta/4$, all
noisy active counts have error at most $\nu/2$, all noisy buffer
counts have error at most $g_{F}$, and for every completed block
and each witness $p_{j}$, its starting value $y=FU^{\top}p_{j}$
at the beginning of the block satisfies 
\begin{equation}
|(W-w)^{\top}y|+|(V-v)^{\top}y|\le\sqrt{t/d}\,\|y\|.\label{eq:projection}
\end{equation}
 
\end{lem}
\begin{proof}
Conditional on the transcript at the start of a block, $y$ is fixed
for each witness. We can sample all $t$ update noises and the signed-release
noise at that time and keep them hidden until use. On completion,
the two errors are 
\begin{align*}
(W-w)^{\top}y & =\sum^{t}_{i=1}\eta^{\top}_{i}y,\\
(V-v)^{\top}y & =\xi^{\top}y.
\end{align*}
Before conditioning on completion, $\sum^{t}_{i=1}\eta^{\top}_{i}y$
and $\xi^{\top}y$ each have law $N(0,t\sigma^{2}\|y\|^{2})$. If
$y\ne0$, the standardized threshold is 
\[
\frac{\sqrt{t/d}\,\|y\|/2}{\sqrt{t}\,\sigma\|y\|}=\frac{1}{2\sqrt{d}\,\sigma}.
\]
Thus, for a fixed witness, conditional on the transcript before the
block,
\[
\Pr\left[\text{block completes},\ |(W-w)^{\top}y|+|(V-v)^{\top}y|>\sqrt{t/d}\,\|y\|\mid\text{past}\right]\le4e^{-1/(8d\sigma^{2})}.
\]
 For $y=0$ both projections are zero. For an active count, the Gaussian
tail gives $\Pr(|\widehat{m}-m|>\nu/2)=\Pr(|Z|>1/(2\sigma))\le2e^{-1/(8\sigma^{2})}$.
Union bounds over the at most $dN$ witness-attempt pairs and $K_{{\rm up}}$
active counts give failure probability at most 
\[
4dNe^{-1/(8d\sigma^{2})}+2K_{{\rm up}}e^{-1/(8\sigma^{2})}\le\frac{\beta}{8},
\]
by \eqref{eq:noise} and $N\le K_{{\rm up}}$. The buffer tail in
\eqref{eq:spanpar} gives per-count failure probability at most 
\begin{align*}
\Pr\left[\left|\widehat{b}-\left|\mathcal{B}\right|\right|>g_{F}\mid\text{past}\right] & \le2\exp\left(-\log\frac{16(N+d+1)}{\beta}\right)=\frac{\beta}{8(N+d+1)}.
\end{align*}
Lemma~\ref{lem:private-caps} bounds the number of counts to be $N+d+1$.
Using union bound we obtain the claim.
\end{proof}

In the non-private analysis, the unsigned and signed sums satisfy
$|V^{\top}y|\le W^{\top}y$ for every feasible working point. Noise
may violate this relation. Lemma \ref{lem:accuracy} bounds the additional
error for each witness. The denominator of the rescaling matrix in
\eqref{eq:rescale} is chosen to compensate for the resulting upper
bound on the quadratic error.
\begin{lem}
\label{lem:accepted} On every acceptance $Q\succ0$ and $\det Q>2$.
If the block satisfies \eqref{eq:projection} and $K\subseteq\im U$
before rescaling, then $\|F^{+}U^{\top}p_{j}\|\le\|FU^{\top}p_{j}\|$
for every witness.  
\end{lem}
\begin{proof}
For a witness $p_{j}\in K$, put $y=FU^{\top}p_{j}$. Since $\widetilde{a}^{\top}_{i}y\ge0$,
\[
|v^{\top}y|\le\sum_{i}\lambda_{i}\widetilde{a}^{\top}_{i}y=w^{\top}y.
\]
By the triangle inequality,
\[
|V^{\top}y|\le|v^{\top}y|+|(V-v)^{\top}y|\le|W^{\top}y|+|(W-w)^{\top}y|+|(V-v)^{\top}y|.
\]
Therefore \eqref{eq:projection} gives 
\begin{align*}
|V^{\top}y| & \le|W^{\top}y|+\sqrt{t/d}\,\|y\|,\\
(V^{\top}y)^{2} & \le2(W^{\top}y)^{2}+(2t/d)\|y\|^{2}.
\end{align*}
Substituting into \eqref{eq:rescale} gives 
\begin{align*}
\|F^{+}U^{\top}p_{j}\|^{2} & =y^{\top}Qy\\
 & =\frac{\|y\|^{2}+\alpha(V^{\top}y)^{2}-2\alpha(W^{\top}y)^{2}}{1+2\alpha t/d}\\
 & \le\frac{(1+2\alpha t/d)\|y\|^{2}}{1+2\alpha t/d}\\
 & =\|y\|^{2}.
\end{align*}
Positive definiteness and $\det Q>2$ follow from Lemma \ref{lem:det-progress}.
\end{proof}

Lemma \ref{lem:accepted} shows that an accepted rescaling preserves
the witness lengths on the accuracy event. We now lower-bound the
probability that a block either returns a point or passes the acceptance
test, conditional on the history at the start of the block but not
on global accuracy. When all counts in a completed block are accurate,
its total weight is $t$; the noisy unsigned sum must remain small
and the noisy signed sum must be large.
\begin{lem}
\label{lem:attempt} Conditional on the transcript at the start of
any attempted block, the probability that it returns a point or accepts
a rescaling is at least $1/32$.  
\end{lem}
\begin{proof}
\textit{Unsigned update.} The selected rows satisfy 
\begin{align*}
W^{\top}u & =\frac{1}{m_{\nu}}\sum_{i\in I}W^{\top}\widetilde{a}_{i}\le0,\\
\|u\| & \le\frac{1}{m_{\nu}}\sum_{i\in I}\|\widetilde{a}_{i}\|=\frac{m}{m_{\nu}}\le1.
\end{align*}
The new update noise is independent of the continue decision and centered.
Conditioning on the state of a continued step gives 
\[
\E\left[\|W+u+\eta\|^{2}\mid W,u,\text{continue}\right]=\|W\|^{2}+2W^{\top}u+\|u\|^{2}+r\sigma^{2}\le\|W\|^{2}+2.
\]
With the state frozen on early return, iterate this estimate from
$W=0$ to get $\E\left[\|W\|^{2}\right]\le2t$. The two failure bounds
in the attempt (conditional on the transcript at the start of the
block) are 
\begin{align*}
\Pr\left[\text{complete and }\|W\|^{2}>16t\right] & \le\frac{2t}{16t}=\frac{1}{8},\\
\Pr\left[\text{some }|\widehat{m}-m|>\nu/2\right] & \le2te^{-1/(8\sigma^{2})}\le\frac{1}{16}.
\end{align*}
With accurate counts, a continued step has $m\ge\widehat{m}-\nu/2>3\nu/2$.
Hence $m_{\nu}=m$ and each step adds $m/m_{\nu}=1$ to the sum of
weights. Thus the attempt returns early or completes with $\|W\|^{2}\le16t$
and $\sum_{i}\lambda_{i}=t$ with probability at least $1-1/8-1/16=13/16$.

\textit{Signed update.} Fix a completed unsigned transcript with these
two properties. Lemma \ref{lem:signed-progress} gives $\|v\|\ge17\sqrt{t}$
with conditional probability at least $1/12$. Also 
\begin{align*}
\Pr\left[\|\xi\|>\sqrt{t}\right] & \le\frac{\E\left[\|\xi\|^{2}\right]}{t}=r\sigma^{2}\le\frac{1}{10000}
\end{align*}
On the two events, $\|V\|\ge\|v\|-\|\xi\|\ge16\sqrt{t}$. Conditional
on the completed transcript, their intersection has probability at
least $1/12-1/10000\ge1/16$. Counting early return as success gives
a total probability at least $\frac{13}{16}\cdot\frac{1}{16}>\frac{1}{32}$. 
\end{proof}

As in the non-private analysis, it remains to upper bound the eigenvalues
of $R$. The signed-release noise in an accepted block is affected
by the acceptance decision, so we cannot assume that it is Gaussian
after conditioning on acceptance. Instead we bound the noise across
all attempts, including rejections. Filtering controls the deterministic
trace increment, and a moment bound controls the multiplicative contribution
from noise.
\begin{lem}
\label{lem:cap} With probability at least $1-\beta/8$, every metric
through termination, including the metric of the last accepted rescaling,
satisfies $R\preceq\Lambda I_{r}$, where $\Lambda=e^{30L}$.  
\end{lem}
\begin{proof}
For each active row at the start of a block, $q_{i}\ge\theta$ and
\[
\|F^{\top}\widetilde{a}_{i}\|=\frac{\|c_{i}\|}{\|F^{-\top}c_{i}\|}=\frac{1}{q_{i}}\le\frac{1}{\theta}.
\]
Every update contributes total weight $m/\max\{m,\nu\}\le1$, so $\|F^{\top}v\|\le\frac{t}{\theta}$
for a completed block, where $v=\sum_{i\in{\cal A}}\lambda_{i}\operatorname{sign}(g^{\top}\widetilde{a}_{i})\widetilde{a}_{i}$.
On acceptance, $R^{+}=F^{\top}QF$. Dropping the negative term in
\eqref{eq:rescale}, using its denominator at least one, and substituting
$V=v+\xi$ gives 
\begin{align}
\tr\left(R^{+}\right) & \le\tr\left(R\right)+\alpha\|F^{\top}(v+\xi)\|^{2}\nonumber \\
 & \le\tr\left(R\right)+2\alpha t^{2}/\theta^{2}+2\alpha\|F^{\top}\xi\|^{2}.\label{eq:traceupdate}
\end{align}
This is an inequality for every accepted realization. A rejection
leaves $R$ unchanged. At compression, $\tr\left(R^{+}\right)=\tr(RPP^{\top})\le\tr\left(R\right)$
since $0\preceq PP^{\top}\preceq I$.

To control the multiplicative trace increase over all attempts, including
rejected ones, we normalize the squared transformed noise by the starting
trace. This avoids conditioning on acceptance. For attempt $j$ presample
its signed-release noise $\xi_{j}$ and define 
\[
X_{j}=\frac{\|F^{\top}\xi_{j}\|^{2}}{t\sigma^{2}\tr\left(R\right)}
\]
using the starting metric of that attempt. Use $X_{j}=0$ for unused
attempts. The conditional distribution of $X_{j}$ before an attempt
is a convex combination of squares of independent standard Gaussians.
Indeed, if $\lambda_{i}$ are the eigenvalues of $R$, the weights
are $\lambda_{i}/\tr\left(R\right)$. Jensen's inequality for the
exponential gives 
\[
\E\left[e^{X_{j}/4}\mid\text{past}\right]\le\sum_{i}\frac{\lambda_{i}}{\tr\left(R\right)}\E\left[e^{Z^{2}_{i}/4}\right]=\sqrt{2}\sum_{i}\frac{\lambda_{i}}{\tr\left(R\right)}=\sqrt{2},
\]
where for $Z_{i}\sim N(0,1)$ we have $\E\left[e^{Z^{2}_{i}/4}\right]=\sqrt{2}$.
Let $\mathcal{F}_{j-1}$ contain the history before the noise of attempt
$j$ is sampled, including earlier presampled noises. Then
\[
\begin{aligned}\E\left[e^{\sum^{j}_{u=1}X_{u}/4}\right] & =\E\left[e^{\sum_{u<j}X_{u}/4}\E[e^{X_{j}/4}\mid\mathcal{F}_{j-1}]\right]\\
 & \le\sqrt{2}\,\E\left[e^{\sum_{u<j}X_{u}/4}\right].
\end{aligned}
\]
Iterating gives $\E[e^{\sum^{N}_{j=1}X_{j}/4}]\le(\sqrt{2})^{N}$.
Markov's inequality then gives 
\begin{align}
\Pr\!\left[\sum^{N}_{j=1}X_{j}>4(N\log\sqrt{2}+\ell)\right] & \le\frac{\E\left[\exp(\sum^{N}_{j=1}X_{j}/4)\right]}{e^{N\log\sqrt{2}+\ell}}\le e^{-\ell}=\frac{\beta}{8}.\label{eq:Xbound}
\end{align}
The noises can be included in the analysis filtration after their
attempts. This calculation includes rejected attempts, so it does
not condition the law of $\xi_{j}$ on the acceptance decision.

Let $Z_{j}$ be the metric trace just after attempt $j$, with $Z_{0}=d$.
For padded attempts after termination, keep $Z_{j}=Z_{j-1}$. A compression
after the last attempted block can only decrease the trace. Between
attempts, compression can only decrease the trace, so 
\[
Z_{j}\le(1+2\alpha t\sigma^{2}X_{j})Z_{j-1}+\frac{2\alpha t^{2}}{\theta^{2}}\mathbf{1}_{\{\text{attempt }j\text{ accepts}\}}.
\]
Thus the initial value and every additive increment are each multiplied
by at most the full product $\prod^{N}_{j=1}(1+2\alpha t\sigma^{2}X_{j})$.
There are at most $h$ increments, so $1+x\le e^{x}$ gives 
\begin{align*}
\tr\left(R\right) & \le(d+2\alpha t^{2}h/\theta^{2})\exp\left(2\alpha t\sigma^{2}\sum^{N}_{j=1}X_{j}\right)\\
 & \le\left(d+\frac{ht}{32\theta^{2}}\right)\exp\left(\frac{N\log\sqrt{2}+\ell}{80000dJ}\right)\qquad\text{on the event of \eqref{eq:Xbound}.}
\end{align*}
For the constants, $h\le102dL$ and $d+ht/(32\theta^{2})\le10^{5}d^{4}(1+L)/\omega^{2}_{0}$.
Its logarithm is at most $24L$ by $L\ge\log2$, $\log(1+L)\le L$,
and $\log d,\log(1/\omega_{0})\le L$. Also $N\le129(h+\ell)$, $J\ge\max\{1,\ell\}$,
and $d\ge1$. Thus the exponent is at most $130(102L+1)/80000\le L$.
We get $\tr\left(R\right)\le e^{25L}\le\Lambda$. Since $R$ is positive
semidefinite, $\lambda_{\max}(R)\le\tr R$. 
\end{proof}

We can now reuse the determinant argument from the non-private analysis.
It depends only on the acceptance test, compression rule, and an upper
bound on the eigenvalues of the metric, all of which hold on the event
in Lemma \ref{lem:cap}.
\begin{lem}
\label{lem:det} On the event in Lemma~\ref{lem:cap}, the algorithm
cannot reach $h$ accepted rescalings.  
\end{lem}
\begin{proof}
On the event in Lemma \ref{lem:cap}, apply Lemma \ref{lem:det-progress}
with $\Lambda=e^{30L}$. The number of accepted rescalings is at most
$30dL/\log2<h$.
\end{proof}

The upper bound on the eigenvalues of $R$ controls progress, but
we must still show that private compression preserves the invariant.
We use Lemma \ref{lem:exact-filter} to ensure that buffered rows
are tight and Lemma \ref{lem:accepted} to preserve witness lengths.
The buffer threshold ensures that a successful span release covers
at least one row whose projection onto the search space is nonzero,
so compression strictly reduces the dimension.
\begin{lem}
\label{lem:private-invariant}Assume \eqref{eq:margin-lower-bound}.
Suppose all span calls satisfy Theorem \ref{thm:private-span} and
the accuracy bounds in Lemma \ref{lem:accuracy} hold. Then $K\subseteq\im U$,
the witness lengths satisfy $\|FU^{\top}p_{j}\|\le1$, and $T^{*}\subseteq\mathcal{A}$
throughout. Every submission strictly lowers the dimension.
\end{lem}
\begin{proof}
The conditions hold at initialization. At a filter, Lemma \ref{lem:exact-filter}
certifies that each row entering the buffer is tight on $K$. The
rows dropped with $c_{i}=0$ also vanish on the current space. A submission
has $|D_{j}|=|\mathcal{B}|\ge\widehat{b}-g_{F}>2E_{F}$. The level-zero
span on $D_{j}$, released by the buffer tree, contains at least $|D_{j}|-E_{F}>0$
occurrences. Each has $U^{\top}a_{i}\ne0$ because the search space
has stayed fixed since it entered the buffer. That span is contained
in $S$, so $U^{\top}S\ne\{0\}$ and the dimension drops. All normals
in $S$ are linear combinations of submitted tight rows. Thus $K\subseteq\im U\cap S^{\perp}$,
and \eqref{eq:compression-preserves} preserves the first two conditions.
At a rescaling, Lemma \ref{lem:accepted} preserves the witness bounds
on the accuracy event. No row in $T^{*}$ is removed by filtering,
so $T^{*}\subseteq\mathcal{A}$ follows.
\end{proof}

The invariant guarantees that all rows of the maximum support remain
active. Consequently, the noisy count at termination controls the
error on $T^{*}$. To bound the total number of violated inequalities,
we must also count the filtered rows that are still in the buffer
or that were not covered by a released span. A covered row has zero
slack in every subsequent search subspace.
\begin{lem}
\label{lem:private-return}Under the hypotheses of Lemma \ref{lem:private-invariant},
suppose the algorithm returns $p$ and that at most $n_{{\rm miss}}$
submitted occurrences do not belong to the sum of all subspaces released
so far. Then
\begin{align*}
\#\{i\in T^{*}:a^{\top}_{i}p\le0\} & \le3\nu,\\
\#\{i:a^{\top}_{i}p<0\} & \le3\nu+n_{{\rm miss}}+2E_{F}+2g_{F}.
\end{align*}
\end{lem}
\begin{proof}
If $r=0$, the invariant gives $K=\{0\}$ and the returned zero has
no error. Otherwise the block returns when $\widehat{m}\le2\nu$,
so $m=|I|\le\widehat{m}+\nu/2\le3\nu$. If $W\ne0$, each active slack
has the sign of $\widetilde{a}^{\top}_{i}W$ by \eqref{eq:coords}
and the output rule. If $W=0$, then $I=\mathcal{A}$. In either case
at most $3\nu$ active occurrences have nonpositive slack. This bounds
the nonpositive slacks in $T^{*}$ because $T^{*}\subseteq\mathcal{A}$.
Any submitted occurrence in the sum of the released subspaces has
zero slack in the final search space by \eqref{eq:compress}. Rows
dropped with $c_{i}=0$ likewise have zero slack. At the last buffer
test, $\widehat{b}\le2E_{F}+g_{F}$ gives $|\mathcal{B}|\le\widehat{b}+g_{F}\le2E_{F}+2g_{F}$.
Thus at most $n_{{\rm miss}}+2E_{F}+2g_{F}$ inactive occurrences
can have negative slack.
\end{proof}

The remaining issue is to bound the number of uncovered submitted
occurrences. Summing the error of the separate batches would give
a bound of order $dE_{F}$. Instead we use the dyadic partition of
the entire submitted prefix: it consists of at most $k_{F}$ disjoint
groups, each of which has already been processed by a span call. This
reduces the accumulated span error to $k_{F}E_{F}$.
\begin{lem}
\label{lem:buffer}The algorithm makes fewer than $2d$ private span
calls. If all span calls succeed, then, at any return of a point,
all but at most $k_{F}E_{F}$ submitted row occurrences belong to
the sum of all subspaces released so far.
\end{lem}
\begin{proof}
There are at most $d$ submissions by Lemma \ref{lem:private-caps}.
At level $a$ there is one release after every $2^{a}$ submissions,
so 
\[
\#\{\text{span calls}\}\le\sum^{k_{F}-1}_{a=0}\left\lfloor \frac{d}{2^{a}}\right\rfloor <2d.
\]
 Let $j$ be the number of submitted batches at return and write $j=\sum^{m}_{\ell=1}2^{a_{\ell}}$
with $a_{1}>\cdots>a_{m}\ge0$ and $m\le k_{F}$. The $\ell$th group
ends at $j_{\ell}=\sum^{\ell}_{u=1}2^{a_{u}}$. Since $2^{a_{\ell}}\mid j_{\ell}$,
Algorithm \ref{alg:tree} released a span for the group of batches
from $j_{\ell}-2^{a_{\ell}}+1$ through $j_{\ell}$. Each such group
has at most $E_{F}$ uncovered occurrences. For each group, let $S_{a_{\ell}}$
denote its released span. All subsequent search subspaces are contained
in $S^{\perp}_{a_{\ell}}$, so every covered occurrence has zero slack
at return. The groups partition the submitted batches, so at most
$mE_{F}\le k_{F}E_{F}$ occurrences may lie outside the sum of all
released subspaces. For $j=0$, there are no submitted occurrences.
\end{proof}

We now combine the termination, utility, and privacy bounds. Successful
span releases and accurate counts ensure valid submissions, while
the metric bound rules out reaching the acceptance cap. The attempt
tail bound controls the probability of exhausting the remaining attempts.
At a successful return, Lemmas \ref{lem:private-return} and \ref{lem:buffer}
bound the errors from the active, buffered, and uncovered submitted
rows; privacy follows from Lemma \ref{lem:privacy}.
\begin{proof}[Proof of Theorem~\ref{thm:main}]
Privacy follows from Lemma \ref{lem:privacy}. By Lemma \ref{lem:buffer}
and Theorem \ref{thm:private-span}, the probability of any span failure
is at most $2d\delta_{F}\le\beta/8$. On the span and accuracy events,
Lemma \ref{lem:private-invariant} rules out failure at a submission.
On the metric event, Lemma \ref{lem:det} rules out reaching $h$
acceptances. Lemmas \ref{lem:attempt} and \ref{lem:attempt-tail}
bound the probability of exhausting the block cap on these events
by $\beta/8$. The sum of the failure bounds is at most $2d\delta_{F}+\beta/4+\beta/8+\beta/8<\beta$.
On these events, Lemma \ref{lem:private-invariant} gives $K\subseteq\im U$
throughout. If $K\ne\{0\}$, then $r>0$ at return, and the output
of Algorithm \ref{alg:block} is either $UF^{-1}W/\|UF^{-1}W\|$ or
$Ue_{1}$, both of norm one. For $K=\{0\}$, the output is zero if
$r=0$ and otherwise is a unit vector. At a return on these events,
Lemma \ref{lem:buffer} gives $n_{{\rm miss}}\le k_{F}E_{F}$. Applying
Lemma \ref{lem:private-return} gives 
\begin{equation}
\begin{aligned}\#\{i\in T^{*}:a^{\top}_{i}p\le0\} & \le3\nu,\\
\#\{i:a^{\top}_{i}p<0\} & \le3\nu+(k_{F}+2)E_{F}+2g_{F}.
\end{aligned}
\label{eq:private-concrete}
\end{equation}

Finally $K_{{\rm up}}=O(d(dL+\log(1/\beta)))$. Since $\log(1/\beta)\le1/\beta$
and $dL\ge\log2$, this also gives $K_{{\rm up}}+d+1\le Cd^{2}L/\beta$
after adjusting $C$. In \eqref{eq:noise} this yields $J\le\log(Cd^{3}L/\beta^{2})=O\!\left(\log\frac{CdL}{\beta\delta}\right)$.
Substituting $\sigma^{-2}=10^{4}dJ$ into the definition of $\nu$
gives $\nu=O(E_{{\rm a}})$. The logarithm in \eqref{eq:spanpar}
is at most $J$, so $g_{F}\le\nu\sigma\sqrt{2J}=O(\nu)$. Using $k_{F}=O(\log(2d))$
and \eqref{eq:spanpar} gives 
\[
(k_{F}+2)E_{F}=O\!\left(\frac{d^{2}\log^{2}(2d)}{\eps}\log\frac{Cd}{\beta\delta}\right).
\]
This proves the error bounds.

\textit{Arithmetic cost.} Reuse the transformed rows between coordinate
changes. Scanning the rows, forming the clipped sum, and updating
all weights costs $O(nd)$ per update. Forming the signed sum costs
another $O(nd)$ per completed block. Filtering and recomputing transformed
rows costs $O(nd^{2})$ per pass. A basis or metric factorization
costs $O(d^{3})$ at a coordinate change. Since there are at most
$N+d+1$ filtering passes and coordinate changes, the arithmetic outside
private span calls is bounded by 
\[
O\!\bigl((K_{{\rm up}}+N)nd+(N+d+1)(nd^{2}+d^{3})\bigr).
\]
Add the cost of fewer than $2d$ calls to the private span algorithm,
each with polynomial arithmetic and sampling cost, to obtain the claimed
complexity in the exact arithmetic model. 
\end{proof}

\section{Algorithm for private non-homogeneous LPs}

\label{sec:lp-application}

In this section, we consider general LPs of the form $Ax\leq b,x\geq0$
where the coefficients in $A\in\R^{n\times d}$ and $b\in\R^{n}$
are integers. We assume that we are given a public integer value $H\geq1$
that upper bounds the maximum absolute value of a coefficient in $A$
and $b$. where $H$ is a public integer value. We give a reduction
to a homogeneous LP in $D=d+1$ dimensions and prove Corollary \ref{cor:lp-guarantee}.
The reduction uses the homogeneization approach of Dunagan and Vempala
\cite{dv}.

\subsection{The algorithm}

We use the following public parameters
\[
D=d+1,\qquad B_{{\rm box}}=d\,d!H^{d},\qquad\omega_{0}=\frac{1}{D^{D/2}B_{{\rm box}}H^{D-1}}.
\]
We introduce the homogenized system. Let $(z,s)\in\R^{d}\times\R$
and use the homogeneous inequalities
\begin{equation}
\underbrace{b_{i}s-a^{\top}_{i}z\ge0\quad(\forall i\in[n])}_{\text{private}},\qquad\underbrace{z\ge0,\quad\boldsymbol{1}^{\top}z\le B_{{\rm box}}s}_{\text{public}}.\label{eq:lp-lift}
\end{equation}
If the original row is $(a_{i},b_{i})=(0,0)$, omit it since $0\le0$
is always satisfied. Let
\[
B_{{\rm err}}=\left\lceil 3\nu+(k_{F}+2)E_{F}+2g_{F}\right\rceil ,
\]
where $\nu,k_{F},E_{F},g_{F}$ are the homogeneous algorithm parameters
in \eqref{eq:noise} and \eqref{eq:spanpar}, evaluated at dimension
$D$ and the public width $\omega_{0}$ above. This is an upper bound
on the number of negative slacks proved in Theorem \ref{thm:main}.
We repeat each public row $B_{{\rm err}}+1$ times. Since the homogeneous
algorithm may violate up to $B_{{\rm err}}$ rows, repeating each
public row more than $B_{{\rm err}}$ times ensures that none of the
public inequalities is violated on the success event.

\begin{algorithm}[H]
\caption{Algorithm for private LPs with integer coefficients}\label{alg:lp}

\begin{algorithmic}[1]
\Require Rows $(a_i,b_i)\in\mathbb Z^d\times\mathbb Z$, public $d,H,\eps,\delta,\beta$.
\State Set $D=d+1$, $B_{\rm box}=d\,d!H^d$, $\omega_0=(D^{D/2}B_{\rm box}H^{D-1})^{-1}$.
\State Compute $B_{\rm err}=\lceil3\nu+(k_F+2)E_F+2g_F\rceil$ at dimension $D$ and width $\omega_0$.
\State $A_{\rm lift}\gets$ the multiset of rows $(-a_i,b_i)$ for $i\in[n]$ with $(a_i,b_i)\ne(0,0)$.
\State Add $B_{\rm err}+1$ copies of each of the $d+1$ public rows $(e_j,0)$ ($j\in[d]$) and $(-\boldsymbol 1,B_{\rm box})$ to $A_{\rm lift}$.
\State Run Algorithm~\ref{alg:private} on $A_{\rm lift}$ with parameters $D,\omega_0,\eps,\delta,\beta$.
\If{a point $(z,s)$ is returned with $z\ge0$, $\boldsymbol 1^\top z\le B_{\rm box}s$ and $s>0$}
\State \Return $x=z/s$.
\Else
\State \Return failure.
\EndIf
\end{algorithmic}
\end{algorithm}

\subsection{Analysis}
\begin{lem}
\label{lem:lp-box}If $Ax\le b$, $x\ge0$ is feasible, there exists
a feasible point $x^{*}$ with $\boldsymbol{1}^{\top}x^{*}\le B_{{\rm box}}$.
\end{lem}
\begin{proof}
Let $x^{(0)}$ be any feasible point. Minimize $\boldsymbol{1}^{\top}x$
over the feasible set. A minimum is attained since
\[
\{x:Ax\le b,\ x\ge0,\ \boldsymbol{1}^{\top}x\le\boldsymbol{1}^{\top}x^{(0)}\}
\]
is nonempty and compact. Choose an extreme point $x^{*}$ of the compact
set of minimizers. It is also an extreme point of the feasible set:
if $x^{*}=(x^{(1)}+x^{(2)})/2$ for two feasible points, minimality
gives
\[
\boldsymbol{1}^{\top}x^{(1)}=\boldsymbol{1}^{\top}x^{(2)}=\boldsymbol{1}^{\top}x^{*},
\]
so both points are minimizers and hence $x^{(1)}=x^{(2)}=x^{*}$.

The normals of the inequalities tight at $x^{*}$, including the nonnegativity
inequalities, span $\R^{d}$. Otherwise a nonzero vector $v$ orthogonal
to these normals would satisfy $x^{*}\pm\eta v$ feasible for sufficiently
small $\eta>0$: the tight inequalities are unchanged, and for every
other inequality $c^{\top}x\le u$ choose
\[
\eta|c^{\top}v|<u-c^{\top}x^{*}\quad\text{if }c^{\top}v\ne0.
\]
This contradicts extremality. Thus there are $d$ independent tight
inequalities forming a system $Mx^{*}=u$ with $M\in\mathbb{Z}^{d\times d}$,
$u\in\mathbb{Z}^{d}$ and entries of magnitude at most $H$. By Cramer’s
rule,
\[
x^{*}_{j}=\frac{\det M_{j}}{\det M},\qquad1\le|\det M|,\qquad|\det M_{j}|\le d!H^{d},
\]
where $M_{j}$ replaces column $j$ of $M$ by $u$. Therefore
\[
0\le x^{*}_{j}\le d!H^{d}\quad(j\in[d]),\qquad\boldsymbol{1}^{\top}x^{*}\le d\,d!H^{d}=B_{{\rm box}}.
\]
\end{proof}

\begin{lem}
\label{lem:lp-width}The homogeneous system \eqref{eq:lp-lift} satisfies
the width assumption \eqref{eq:margin-lower-bound} for the public
value $\omega_{0}=(D^{D/2}B_{{\rm box}}H^{D-1})^{-1}$. Repeating
the public rows does not change this bound.
\end{lem}
\begin{proof}
Let $g_{i}$ be the nonzero normals of the homogeneous inequalities
in \eqref{eq:lp-lift}, and $K=\{p\in\R^{D}:g^{\top}_{i}p\ge0\text{ for all }i\}$.
Fix $i$ for which $g^{\top}_{i}p>0$ at some $p\in K$. By scaling,
the set $\{p\in K:g^{\top}_{i}p\ge1\}$ is nonempty. Take
\[
p=\arg\min\left\{ \|y\|^{2}:y\in K,\ g^{\top}_{i}y\ge1\right\} .
\]
The minimum exists since the objective has bounded sublevel sets.
If $g^{\top}_{i}p>1$, then
\[
\frac{p}{g^{\top}_{i}p}\in K,\qquad g^{\top}_{i}\frac{p}{g^{\top}_{i}p}=1,\qquad\left\Vert \frac{p}{g^{\top}_{i}p}\right\Vert <\|p\|.
\]
This contradicts minimality, so $g^{\top}_{i}p=1$.

Let $h_{1},\ldots,h_{r-1}$ be a basis selected from the row normals
tight at $p$, and form
\[
M=\begin{pmatrix}g^{\top}_{i}\\
h^{\top}_{1}\\
\vdots\\
h^{\top}_{r-1}
\end{pmatrix}\in\mathbb{Z}^{r\times D},\qquad Mp=e_{1}.
\]
The rows are independent, since $g^{\top}_{i}p=1$ and $h^{\top}_{j}p=0$.
We claim $p\in\im M^{\top}$. Otherwise write $p=p_{0}+v$ with $p_{0}\in\im M^{\top}$,
$v\ne0$ and $Mv=0$. For sufficiently small $0<\eta<1$,
\[
M(p-\eta v)=e_{1},\qquad g^{\top}_{j}(p-\eta v)\ge0\quad\text{for all }j.
\]
Indeed the tight rows are orthogonal to $v$, while for every row
with $g^{\top}_{j}p>0$ and $g^{\top}_{j}v\ne0$, we choose $\eta<g^{\top}_{j}p/|g^{\top}_{j}v|$.
But
\[
\|p-\eta v\|^{2}=\|p_{0}\|^{2}+(1-\eta)^{2}\|v\|^{2}<\|p\|^{2},
\]
a contradiction. Hence $p\in\im M^{\top}$ and
\[
\begin{aligned}p & =M^{\top}(MM^{\top})^{-1}e_{1},\\
\|p\|^{2} & =e^{\top}_{1}(MM^{\top})^{-1}e_{1}=\frac{\det((MM^{\top})_{-1,-1})}{\det(MM^{\top})}\le\prod^{r-1}_{j=1}\|h_{j}\|^{2}.
\end{aligned}
\]
The final inequality uses $\det(MM^{\top})\ge1$ (a positive integer)
and Hadamard’s inequality for the Gram matrix of the $h_{j}$. The
subscript $-1,-1$ removes the first row and column; the empty determinant
is one.

The ordinary rows have norm at most $\sqrt{D}H$; the bounding row
$(-\boldsymbol{1},B_{{\rm box}})$ has norm at most $\sqrt{D}B_{{\rm box}}$.
Among the independent rows of $M$, at most one can be the bounding
row. Using $r\le D$ and $B_{{\rm box}}\ge H\ge1$,
\[
\|g_{i}\|\prod^{r-1}_{j=1}\|h_{j}\|\le D^{D/2}B_{{\rm box}}H^{D-1}=1/\omega_{0}.
\]
Since $p/\|p\|\in K$ and $\|p/\|p\|\|=1$,
\[
\max_{y\in K,\,\|y\|\le1}\frac{g^{\top}_{i}y}{\|g_{i}\|}\ge\frac{g^{\top}_{i}p}{\|p\|\|g_{i}\|}=\frac{1}{\|p\|\|g_{i}\|}\ge\omega_{0}.
\]
Repeated rows leave $K$ and the width condition unchanged.
\end{proof}

We now prove Corollary \ref{cor:lp-guarantee} using these two lemmas.
\begin{proof}[Proof of Corollary \ref{cor:lp-guarantee}]
\textit{Utility.} By Lemmas \ref{lem:lp-box} and \ref{lem:lp-width},
the lifted cone contains the nonzero point $(x^{*},1)$ and satisfies
the width assumption. Thus Theorem \ref{thm:main} and its concrete
violation bound \eqref{eq:private-concrete} imply that, with probability
at least $1-\beta$, Algorithm \ref{alg:private} returns a unit vector
$(z,s)$ with at most $B_{{\rm err}}$ negative slacks in the lifted
multiset. Each public row occurs $B_{{\rm err}}+1$ times. A violation
of even one public inequality would give
\[
\#\{\text{negative slacks in }A_{{\rm lift}}\}\ge B_{{\rm err}}+1>B_{{\rm err}},
\]
a contradiction. Thus $z\ge0$ and $\boldsymbol{1}^{\top}z\le B_{{\rm box}}s$.
In particular,
\[
0\le\boldsymbol{1}^{\top}z\le B_{{\rm box}}s,\qquad s=0\ \Longrightarrow\ z=0,
\]
and since $\|(z,s)\|=1$, we have $s>0$. Algorithm \ref{alg:lp}
returns $x=z/s\ge0$. For every retained private row,
\begin{equation}
b_{i}s-a^{\top}_{i}z=s(b_{i}-a^{\top}_{i}x),\qquad a^{\top}_{i}x>b_{i}\ \Longleftrightarrow\ b_{i}s-a^{\top}_{i}z<0.\label{eq:lp-sign}
\end{equation}
The omitted zero rows are always satisfied, so
\[
\#\{i:a^{\top}_{i}x>b_{i}\}=\#\{i:b_{i}s-a^{\top}_{i}z<0\}\le B_{{\rm err}}.
\]

\textit{Privacy.}  Neighboring LP inputs differ by the insertion or
removal of one row $(a_{i},b_{i})$. The map $(a_{i},b_{i})\mapsto(-a_{i},b_{i})$
acts on each row separately. If the additional row is $(a,b)$, the
corresponding lifted multisets satisfy
\[
A_{{\rm lift}}'=\begin{cases}
A_{{\rm lift}}\uplus\{(-a,b)\}, & (a,b)\ne(0,0),\\
A_{{\rm lift}}, & (a,b)=(0,0).
\end{cases}
\]
The public copies are the same in both inputs. Thus the lifted inputs
are neighboring or identical. By Theorem \ref{thm:main}, the output
of Algorithm \ref{alg:private} is $(\eps,\delta)$-differentially
private. The public checks and division $x=z/s$ are post-processing,
so Algorithm \ref{alg:lp} is $(\eps,\delta)$-differentially private
on every input.

\textit{Number of violations and running time.}  With $D=d+1$ and
$L=\log(2D/\omega_{0})$,
\[
\begin{aligned}\log B_{{\rm box}} & =\log d+\log(d!)+d\log H=O(d\log(2dH)),\\
L & =\log(2D)+\tfrac{D}{2}\log D+\log B_{{\rm box}}+(D-1)\log H\\
 & =O(d\log(2dH)).
\end{aligned}
\]
Using $D=O(d)$, we obtain
\[
DL=O(d^{2}\log(2dH)),\qquad\log\frac{CDL}{\beta\delta}=O\left(\log\frac{Cd^{2}\log(2dH)}{\beta\delta}\right).
\]
The proof of Theorem \ref{thm:main} gives
\[
\begin{aligned}\nu & =O\!\left(1+\frac{D}{\eps}\sqrt{\left(DL+\log\frac{1}{\beta}\right)\log\frac{CDL}{\beta\delta}\log\frac{4}{\delta}}\right),\\
g_{F} & =O(\nu),\\
(k_{F}+2)E_{F} & =O\!\left(\frac{D^{2}\log^{2}(2D)}{\eps}\log\frac{CD}{\beta\delta}\right).
\end{aligned}
\]
Substituting these bounds into the definition of $B_{{\rm err}}$
gives
\[
\begin{aligned}B_{{\rm err}}=O\Bigg(1 & +\frac{d}{\eps}\sqrt{\left(d^{2}\log(2dH)+\log\frac{1}{\beta}\right)\log\frac{Cd^{2}\log(2dH)}{\beta\delta}\log\frac{4}{\delta}}\\
 & +\frac{d^{2}\log^{2}(2d)}{\eps}\log\frac{Cd}{\beta\delta}\Bigg),
\end{aligned}
\]
which is the bound in Corollary \ref{cor:lp-guarantee}. The number
of noisy updates is
\[
O\left(D^{2}L+D\log\frac{1}{\beta}\right)=O\left(d^{3}\log(2dH)+d\log\frac{1}{\beta}\right).
\]
The lifted multiset contains at most $n+(d+1)(B_{{\rm err}}+1)$ rows.
The homogeneous algorithm uses polynomially many arithmetic and sampling
operations in this row count and the public parameters. Since the
repeated public row count is polynomial in the dimension, $1/\eps$,
and the relevant logarithmic parameters, this proves the claimed arithmetic
complexity for the reduction.
\end{proof}

\bibliographystyle{alphaurl}
\bibliography{private-lp-refs}

\end{document}